\documentclass[journal]{IEEEtran}
\usepackage{amsmath,amsfonts,graphicx,cite}

\newcommand{\fig}[3]{\begin{figure}[!t]\centering\includegraphics[width=\linewidth]{fig/#1.pdf}\caption{#2}\label{#3}\end{figure}}
\newcommand{\wide}[4][\linewidth]{\begin{figure*}[!t]\centering\includegraphics[width=#1]{fig/#2.pdf}\caption{#3}\label{#4}\end{figure*}}
\newcommand{\eqg}{\mathrm{GOPS}_{\mathrm{eq}}}

\newcommand{\Vconv}{281.80}

\newcommand{\Vnet}{212.61}

\newcommand{\Rnet}{166.63}

\newcommand{\Enet}{175.49}

\newcommand{\Onet}{258.55}

\begin{document}
\title{NeoNTT: Unifying Spatial and NTT-Based Convolution for Quantized CNNs}
\author{Xi~Chen, Yishuo~Meng, Jianfei~Wang, and Chen~Yang%
\thanks{The authors are with the Faculty of Electronic and Information Engineering, Xi'an Jiaotong University, Xi'an, China.}%
\thanks{Xi Chen can be reached at chenxi0101@stu.xjtu.edu.cn.}%
\thanks{\textit{(Corresponding author: Chen Yang.)}}}
\maketitle

\begin{abstract}
Computational demands vary across convolutional neural network (CNN) layers. Direct spatial convolution generally suits pointwise and depthwise layers better, whereas transform-domain convolution can reduce multiplications in dense multichannel layers. Many CNNs mix both types, so separate engines leave one multiplier array idle during layer-by-layer execution. We therefore propose a dual-domain method for quantized CNNs in which spatial and transform-domain convolutions share one multiplier array. We use a single-modulus number-theoretic transform (NTT) to avoid rounding errors. Yet distinct sums can have identical residues. Transform size, twiddle factors, and multiplier widths guide modulus selection. A dot-product bound and the inverse NTT residue yield a sufficient recovery condition. When static analysis is inconclusive, hardware checks the range, triggering spatial recomputation on failure. Our programmable accelerator NeoNTT shares multipliers and cascaded accumulators by aligning product packing with operand splitting for modular multiplication. Each digital signal processing (DSP) slice provides one hardware multiplier. A four-slice processing element performs eight 8-bit integer (INT8) or two 25-bit modular multiply--accumulates per cycle. An extension (EXT) interface supports custom operators. Butterfly pruning, bit-width reduction, and hardware reuse maintain the online filter generator's steady-state throughput without DSPs. In standalone synthesis, it uses 69.27\% fewer lookup tables than a direct design. NeoNTT uses 399 DSPs at 190~MHz on a Xilinx XC7Z100. One bitstream supports 17 configurations of 15 CNNs. Across eight configurations, hybrid execution achieves a $1.29\times$ geometric mean speedup over all-spatial execution. End-to-end inference on NeoNTT sustains \Vnet{} and \Onet{} billion direct-equivalent operations per second (GOPS) for VGG-16 and OpenPose. These rates exceed the array's theoretical spatial peak of 194.56~GOPS by 9.3\% and 32.9\%, respectively. Board readbacks match the spatial INT8 reference byte-for-byte.
\end{abstract}

\section{Introduction}
\IEEEPARstart{I}{n} a convolutional neural network (CNN), direct spatial convolution requires one multiplication per kernel element at each output position for each input--output channel pair. Its computational cost therefore grows rapidly with kernel size. Transform-domain methods convert convolution over a block of output positions into pointwise multiplication of the transformed input and kernel. This can reduce the number of multiplications at the cost of additional forward and inverse transforms. The channel structure of dense convolution helps amortize this cost. Multiple output channels reuse the same transformed input. Each output channel can accumulate contributions from all input channels in the transform domain and then apply a single inverse transform.

Depthwise convolution lacks this cross-channel reuse. Pointwise convolution already requires only one multiplication per input--output channel pair at each spatial position. Direct spatial computation is often more efficient for both types of convolution~\cite{howard2019mobilenetv3}. Thus, even for large kernels, different methods may suit the dense convolutions in OpenPose~\cite{cao2017paf} and the depthwise convolutions in ConvNeXt and RepLKNet~\cite{liu2022convnext,ding2022replknet}. Similar differences arise within a single network. For example, one Inception module in GoogLeNet includes $1\times1$, $3\times3$, and $5\times5$ convolutions~\cite{szegedy2015going}.

Reconfigurable spatial accelerators support a range of kernel sizes~\cite{guo2018angel,wu2024amoeba,wang2024arbitrary} and reduce memory accesses through window reuse and layer fusion~\cite{choi2022edge,waeijen2021convfusion,yun2021mobilenets}. For a $K\times K$ convolution, however, each channel pair still requires $K^2$ products at each output position. To reduce this count, prior work uses the Winograd algorithm for small kernels~\cite{lavin2016fast} and spectral methods for large kernels~\cite{meng2025mixed,meng2026circonv,liu2024spectral,liu2023kernelsharing,niu2020reuse}. As the kernel or tile size increases, ill-conditioned Winograd interpolation matrices can amplify fixed-point rounding errors~\cite{barabasz2020error} (Table~\ref{tab:kernel}). The fast Fourier transform (FFT) supports large tiles, but complex arithmetic complicates hardware design. Twiddle quantization and butterfly rounding can also introduce errors. In contrast, the number-theoretic transform (NTT) uses exact integer arithmetic over a finite ring~\cite{agarwal1975ntt,agarwal1974fnt}. Zero-padding kernels of different sizes to a common size also lets them share one butterfly network. These properties make the NTT suitable for accelerating integer convolution across kernel sizes~\cite{xu2017fnt,zhu2019diminished,he2024sfc,prasetiyo2023ntt,li2024neocnn}.

Prasetiyo \emph{et al.}~\cite{prasetiyo2023ntt} state that NTT convolution introduces no numerical error. They do not discuss the conditions for recovering an integer dot product exactly from its residue. Their implementation uses $q=2^{20}+1$. For arbitrary 8-bit integer (INT8) inputs, this modulus cannot guarantee that sums across channels lie in the centered interval $[-2^{19},2^{19}]$. We found counterexamples to this range condition in offline integer replay on real networks (Table~\ref{tab:range} in Section~\ref{sec:recovery}).

Spatial computation handles layers ill-suited to transforms. It also provides a way to recompute a layer when exact recovery cannot be guaranteed. With separate multiplier arrays for the two domains, one array remains idle during layer-by-layer execution. UniWiG~\cite{kala2019uniwig} maps Winograd convolution and general matrix multiplication to the same array of processing elements (PEs). HybridDNN~\cite{ye2020hybriddnn} reuses PEs for spatial and Winograd convolution. The NTT avoids transform rounding errors even for tiles larger than those typically used in Winograd convolution. These larger tiles can further reduce the number of multiplications per output and accommodate a range of kernel sizes. However, NTT convolution can require substantially wider operands. For example, HybridDNN uses 12 bits to represent transformed activations in its PEs, whereas our single-modulus NTT requires 25 bits per spectral coefficient. The width mismatch between these coefficients and the 8-bit spatial operands complicates array sharing.

Consider the signed $25\times18$-bit multiplier used in this work. In the spatial domain, it can multiply two packed INT8 activations by a common weight. In the NTT domain, a single multiplication involves two 25-bit residues, requiring operand splitting and partial-product recombination. Sharing multipliers while preserving spatial parallelism requires a common accumulation path that can both separate packed products and combine wide partial products.

Prasetiyo \emph{et al.}~\cite{prasetiyo2023ntt} transform filters on chip and cache the resulting spectra for reuse across spatial tiles. However, each output channel still requires its own filter spectrum. The online filter generator must therefore supply spectra at a higher rate as the array processes more output channels in parallel. If each parallel output channel has its own complete transform engine, hardware cost rises as well. For small zero-padded kernels, the first transform pass can skip all-zero rows or columns. The two passes can therefore use different degrees of parallelism to match their respective workloads.

Based on this analysis, we propose a dual-domain method for accelerating convolution in quantized CNNs. We implement it in NeoNTT, a programmable accelerator on a Xilinx XC7Z100 field-programmable gate array (FPGA). NeoNTT supports both direct spatial convolution and NTT convolution on the same multiplier array within a single CNN. For example, a dense $3\times3$ layer can use the NTT to reduce the number of multiplications. A $1\times1$ layer, by contrast, can use direct spatial convolution to avoid the transform overhead. We make three contributions.
\begin{itemize}
\item \emph{Single-modulus NTT convolution and exact integer recovery.} We select the modulus based on transform size, twiddle factors, and multiplier widths. We then derive a sufficient recovery condition from the inverse NTT residue and a bound on the dot-product magnitude. When static analysis is inconclusive, hardware checks the range at runtime. If a check fails, the shared array automatically recomputes the layer in the spatial domain.
\item \emph{A shared dual-domain architecture with custom operators.} We align the boundary between packed INT8 products with the split point for wide modular multiplication. Spatial and modular multiply--accumulate (MAC) operations thus share multipliers and cascaded accumulation paths. An extension (EXT) interface also supports custom operators beyond convolution.
\item \emph{Low-cost, high-throughput online filter transformation.} We prune butterflies, optimize intermediate bit widths, and reuse arithmetic units. In out-of-context synthesis, the resulting filter generator uses 69.27\% fewer lookup tables than the direct design. It maintains the same steady-state throughput without digital signal processing (DSP) slices or block RAMs (BRAMs).
\end{itemize}

\section{Background, Algebraic Basis, and Evaluation Metrics}
\subsection{Convolution and Numerical Accuracy at a Fixed Transform Size}
\fig{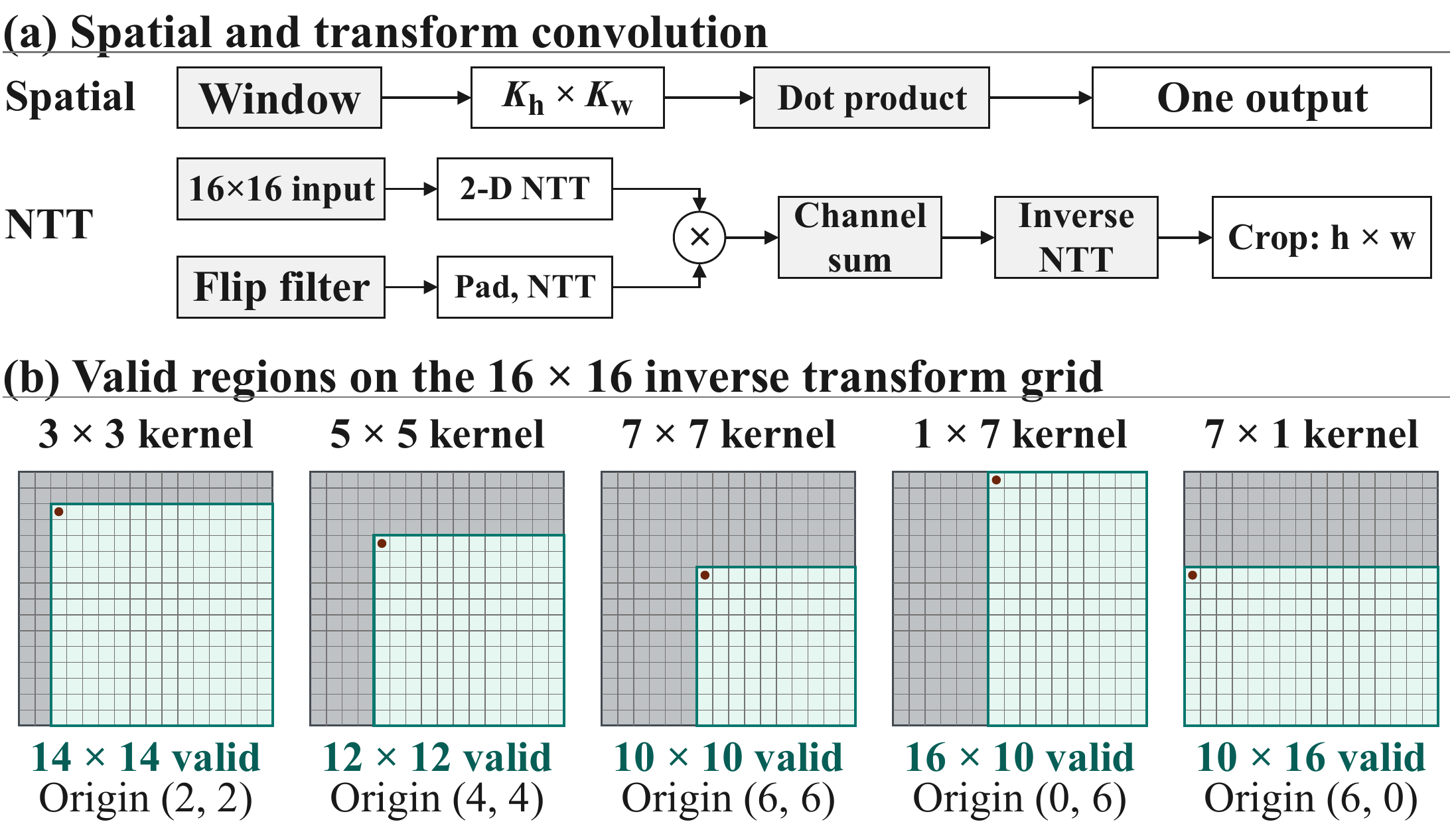}{Convolution on a fixed transform grid. Gray cells contain wraparound terms. Dots mark the first valid output of each tile.}{fig:tiles}
Let $X_c$ denote a $16\times16$ input tile for channel $c$. To implement CNN cross-correlation, we reverse the $K_h\times K_w$ kernel from input channel $c$ to output channel $o$ along both axes. We then zero-pad it to $16\times16$ to obtain $W_{oc}$ [Fig.~\ref{fig:tiles}(a)]. Let $\mathcal N$ denote the two-dimensional NTT modulo $q$, $\mathcal N^{-1}$ its inverse, and $\odot$ elementwise multiplication. We sum the spectral products over the input channels and apply the inverse transform to obtain
\begin{equation}
 Y_o=\mathcal N^{-1}\left(\sum_c \mathcal N(X_c)\odot
 \mathcal N(W_{oc})\right)\pmod q .
 \label{eq:conv}
\end{equation}

Equation~\eqref{eq:conv} computes circular convolution. After discarding the edges containing wraparound terms, the valid output starts at $(K_h-1,K_w-1)$ and has size $h\times w=(17-K_h)\times(17-K_w)$ [Fig.~\ref{fig:tiles}(b)]. Adjacent input tiles overlap by $K_h-1$ rows and $K_w-1$ columns. By adjusting the overlap and cropping, we can use the same transform circuit for both square and strip kernels.

A full output tile requires $hwK_hK_w$ spatial or 256 spectral products per input--output channel pair. For three square kernel sizes, Table~\ref{tab:kernel} lists the product counts and maximum absolute errors of fixed-point Winograd and NTT convolution relative to integer convolution.
\begin{table}[!t]\centering
\caption{Full-tile product counts and maximum absolute integer errors}\label{tab:kernel}
\footnotesize
\begin{tabular*}{\linewidth}{@{\extracolsep{\fill}}cccccc@{}}
\hline
$K$ & Valid & Direct & NTT & Ratio & Winograd / NTT error\\\hline
3 & $14^2$ & 1,764 & 256 & 6.89 & 0 / 0\\
5 & $12^2$ & 3,600 & 256 & 14.06 & 598 / 0\\
7 & $10^2$ & 4,900 & 256 & 19.14 & 2,432 / 0\\\hline
\end{tabular*}
\end{table}

For each kernel size, we generated 1,024 independent single-channel test tiles and compared 4,096 output values. We sampled inputs and weights uniformly from the integers in $[-127,127]$. For undecomposed Winograd $F(2,K)$, we used the first $K$ points in $(0,\pm1,\pm2,\pm1/2)$ together with the point at infinity. We kept 12 fractional bits for transform coefficients and for each one-dimensional transform output. We used round-to-nearest with ties to even and no integer saturation.

Fixed-point Winograd was exact for $3\times3$ kernels in these tests, but its error grew with kernel size. Interpolation point selection, kernel decomposition, tap-wise scaling, bit-width search, and Winograd-aware training can reduce these errors~\cite{alam2022point,huang2020dwm,wang2024lowprecision,andri2022tapwise,mori2023winotrain,mori2024winovici,chen2023paw,fernandez2020winograd,protsenko2024quantfriendly}. However, some methods incur additional computation or training costs. For example, DWM~\cite{huang2020dwm} splits a $5\times5$ convolution into four smaller convolutions and sums their results. WinoTrain~\cite{mori2023winotrain} simulates 8-bit Winograd operations during training. The NTT recovered the integer dot products exactly in all three tests.

\subsection{Single-Modulus Selection and Dual-Domain Throughput}
\label{sec:bgprior}
For an odd modulus $q$, each residue class has exactly one integer representative in $[-(q-1)/2,(q-1)/2]$. This representative equals the original dot product only if the dot product lies in that interval. Multiple pairwise coprime moduli extend the recovery range but require separate computations for each modulus followed by integer reconstruction. A larger single modulus avoids reconstruction but requires wider storage for spectral coefficients and wider modular multipliers.

To implement twiddle multiplication with shifts, consider $q=2^m+1$, where $m$ is a positive multiple of eight. Setting $\omega=2^{m/8}$ gives $\omega^8\equiv-1\pmod q$ and $\omega^{16}\equiv1\pmod q$. For $m=16$, the recovery limit is only $2^{15}$. Even a single-channel $3\times3$ convolution exceeds this limit when all inputs and weights equal 127, giving a dot product of $9\times127^2$.

For $m=24$, the recovery limit rises to $2^{23}$. Recoding the residue $2^{24}$ as the congruent value $-1$ allows every residue to fit the signed 25-bit DSP input. Increasing $m$ to 32 would require 33 bits. Given this tradeoff, NeoNTT uses $q=2^{24}+1$ and $\omega=2^3$~\cite{prasetiyo2023ntt}. Extending the example to 64 input channels still gives $64\times9\times127^2>2^{23}$. We must therefore check the range of the sum across channels.

Although $q$ is composite, the 16-point transform modulo $q$ is invertible because $\omega^8\equiv-1\pmod q$ and $\gcd(16,q)=1$. The two-dimensional normalization factor is
\begin{equation}
 16^{-2}=2^{-8}\equiv-2^{16}\pmod q .\label{eq:normalization}
\end{equation}
Since $2^{24}\equiv-1\pmod q$, we can subtract the high part of a shifted value from its low 24 bits. The forward and inverse transforms and normalization therefore require only shifts, additions, and subtractions. Only the spectral products require general-purpose multipliers.

Wide modular products require more hardware multipliers, so the product count ratios in Table~\ref{tab:kernel} do not directly give the speedup. Let $P_s$ and $P_n$ denote the numbers of spatial and modular MACs per cycle, respectively. For full tiles at the same clock frequency, let $T_s$ and $T_n$ denote the corresponding compute cycle counts. Excluding transforms and data transfers, we obtain
\[
 \frac{T_s}{T_n}=\frac{hwK_hK_w}{256}\,\frac{P_n}{P_s}.
\]
For $3\times3$ convolution, suppose the array performs 512 spatial MACs per cycle. To outperform spatial execution, the array must sustain more than $512\times256/1764\approx74.3$ modular MACs per cycle. Processing one spectral row per cycle across four output channels would yield $4\times16=64$ modular MACs per cycle. Despite a $6.89\times$ reduction in product count, ideal throughput would reach only $0.86\times$ the spatial throughput. Processing two rows concurrently raises this ratio to $1.72$ and requires the filter generator to supply 128 coefficients per cycle.

\wide{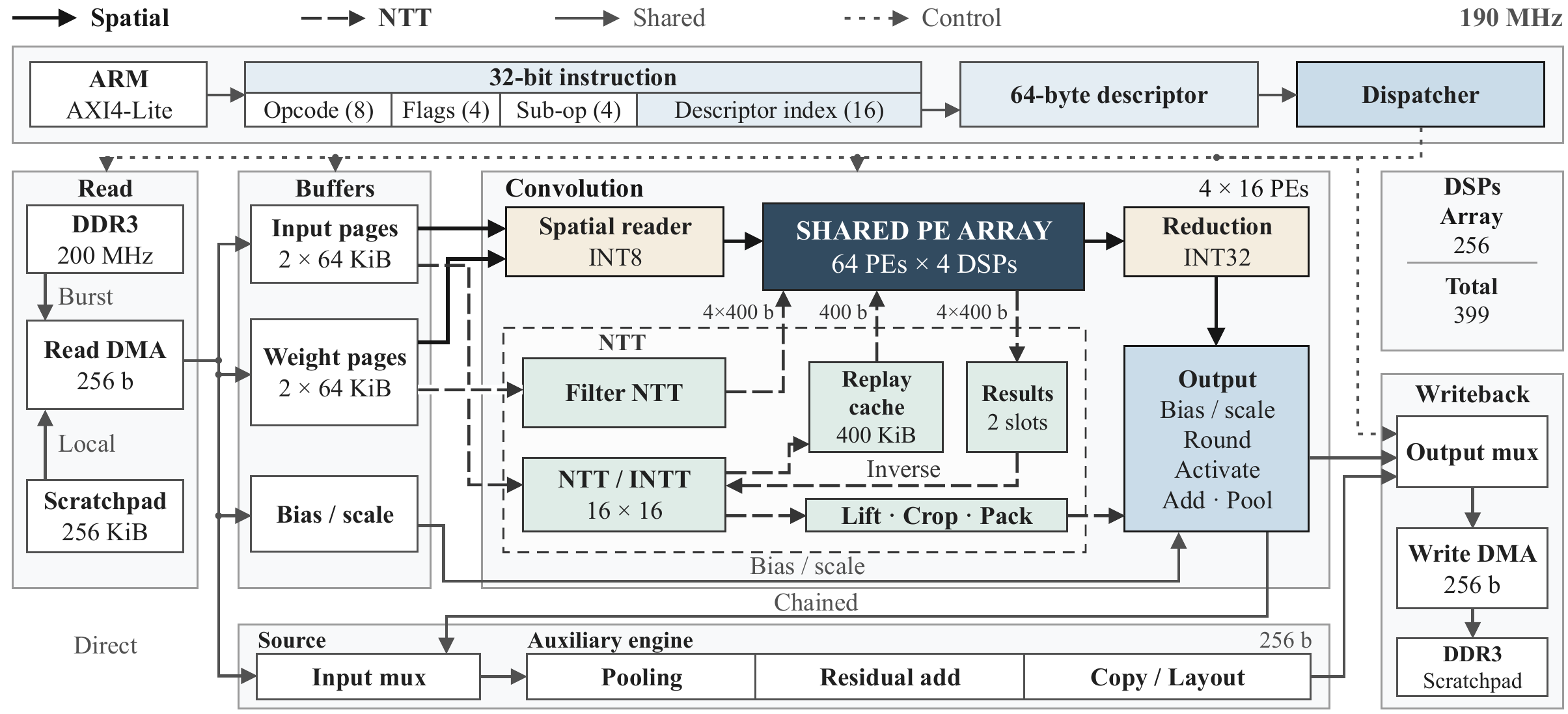}{NeoNTT architecture. Parentheses give instruction field widths in bits. The four PE partitions share each 400-bit activation row and receive independent filter rows. The three NTT bus widths shown at the array apply to single-row mode. In paired-row mode, each path transfers two rows per issue. The auxiliary engine accepts a direct memory access (DMA) stream or chained convolution output.}{fig:sys}
\subsection{Direct-Equivalent Throughput and Timing Boundaries}
Let $H_o\times W_o$ denote the output size, $C_i$ and $C_o$ the input and output channel counts, and $g$ the number of groups. For both domains, we use the direct convolution count of $M=H_oW_oC_o(C_i/g)K_hK_w$ MACs. When timing multiple layers, $M$ sums the MAC counts of all convolutional and fully connected (FC) layers. Each FC weight contributes one MAC per sample. Let $f$ denote the clock frequency in hertz and $T$ the total cycle count. We count two operations per MAC and express the direct-equivalent throughput in billions of operations per second (GOPS) as
\begin{equation}
 \eqg=\frac{2fM}{10^9T}.
 \label{eq:metric}
\end{equation}
The cycle count $T$ includes transforms, transposes, stalls, and pipeline drain. Whole-network timing also includes pooling, residual additions, and interlayer tensor transfers. Dividing~\eqref{eq:metric} by the DSP count and clock frequency in gigahertz gives the direct-equivalent operations per DSP per cycle.

\section{System Architecture and Cross-Domain Execution Model}
\subsection{System-on-Chip Organization and Instruction-Driven Execution}
Fig.~\ref{fig:sys} shows the 64-PE array shared by both domains and its interface to the on-chip auxiliary engine. The host loads instructions and a descriptor table into memory. Each 32-bit instruction specifies an opcode, flags, a sub-opcode, and an index selecting a 64-byte descriptor. The dispatcher uses the descriptor's tensor addresses, dimensions, and operator parameters to schedule tiles and direct memory access (DMA) transfers without host intervention.

\fig{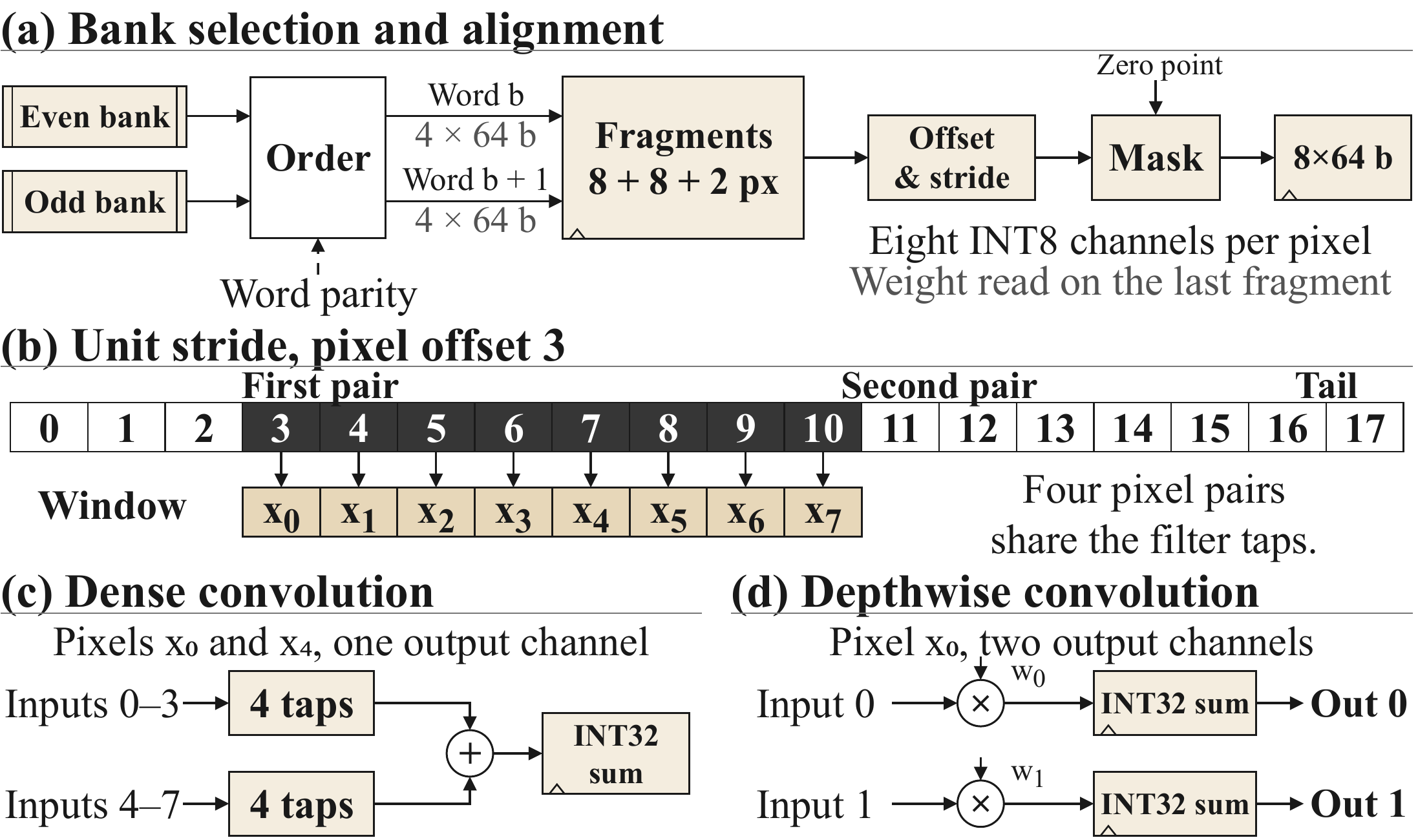}{Spatial operand delivery. Two successive word pairs supply the offset window. Adjacent PEs reduce channels in dense mode and keep them separate in depthwise mode.}{fig:window}
\wide{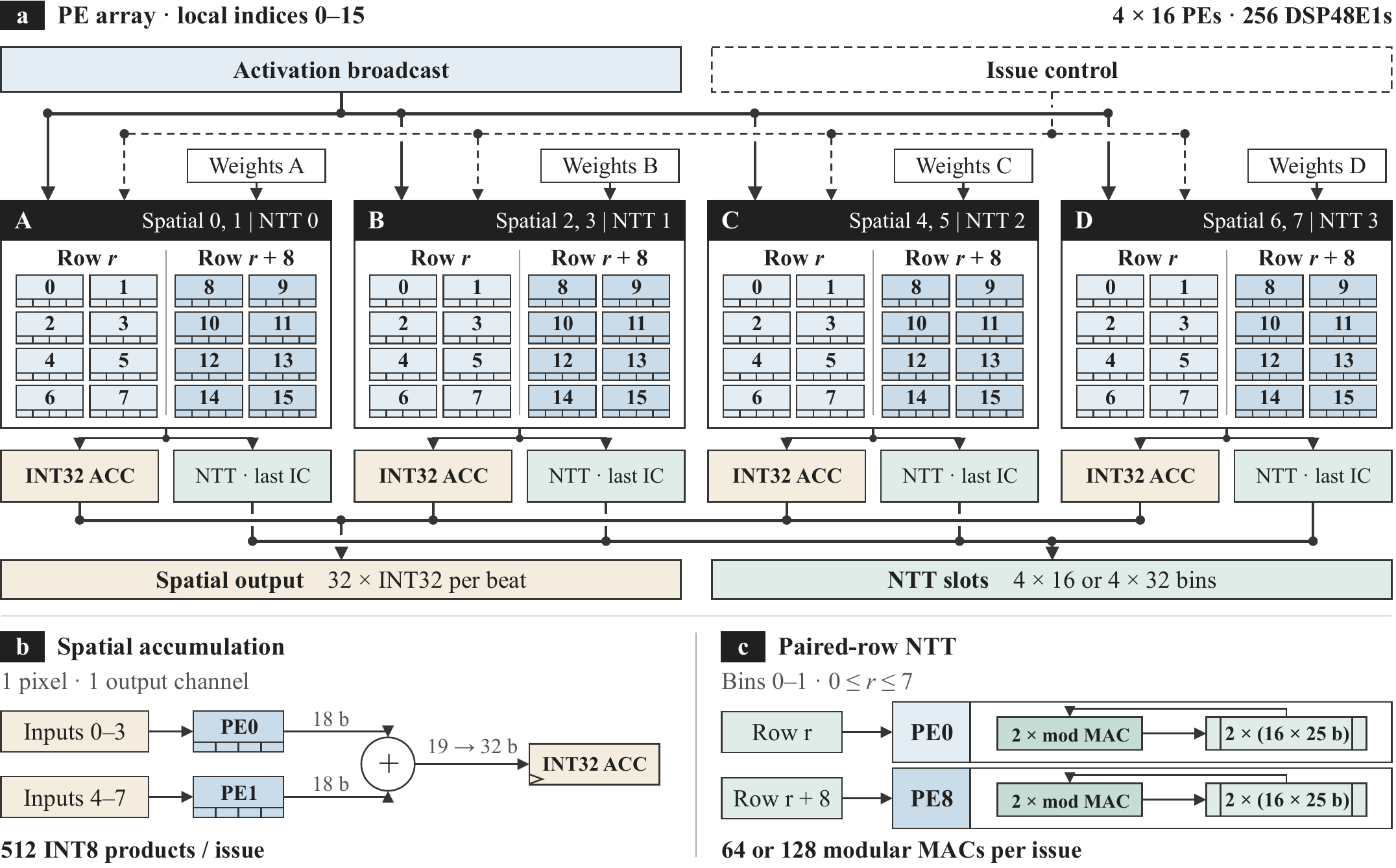}{Four partitions of the shared array. (a) Numbers in the black headers denote output channels. (b) Adjacent PEs contribute to the same spatial sum. (c) The two halves of a partition operate on frequency rows eight positions apart.}{fig:array}
The parity-ordered two-bank reader [Fig.~\ref{fig:window}(a) and (b)] supplies pairs of INT8 words at arbitrary offsets. Each word holds four pixels across eight channels. The reader pads invalid lanes with the activation zero point, and the array reuses each weight across two pixels. Adjacent PEs reduce eight channels in dense, pointwise, and tiled FC layers but operate independently in depthwise layers [Fig.~\ref{fig:window}(c) and (d)]. In NTT mode, four 16-PE partitions share a 400-bit activation spectrum row and receive distinct filter rows. After inverse transformation and cropping, centered lifting recovers in-range integer sums (Section~\ref{sec:recovery}). Both paths share bias addition, per-channel scaling, rounding to nearest even, and INT8 saturation before writing to the scratchpad or external DDR3 memory.

\subsection{Extensible Auxiliary Operator Engine}
EXT supports custom hardware operators. Two input streams, one output stream, and a common control path let them reuse the accelerator's data transfer and synchronization logic. A 16-bit ID in each EXT descriptor selects the module. The sub-opcode selects the operation, and the dispatcher forwards 320 configuration bits unchanged. Designers integrate operators before bitstream generation. Software selects and invokes them at run time. Three built-in modules support max and average pooling, residual addition, tensor copies, and direct-slice channel concatenation.

\subsection{Tile Utilization and Offline Domain Mapping}
\label{sec:selection}
NTT supports dense convolutions with unit stride after mapping, $K_h,K_w\leq8$, and $K_hK_w>1$, subject to hardware and recovery constraints (Section~\ref{sec:recovery}). Packing 16 spatial phases into 48 channels maps AlexNet's stride-4 $11\times11$ conv1 to a unit-stride $3\times3$ convolution. For an $H_o\times W_o$ output and $h\times w$ valid tiles, the tile count and fill efficiency are
\begin{equation}
 n_t=\lceil H_o/h\rceil\lceil W_o/w\rceil,\qquad
 \eta_t=\frac{H_oW_o}{n_t hw}.
\end{equation}
Partially filled boundary tiles reduce $\eta_t$ because each still requires a full transform.

For each eligible layer, we profile both domains offline on the FPGA with identical inputs. We time all operations and transfers through delivery of the next layer's input. For example, timing VGG-16's second convolution~\cite{simonyan2015very} includes $2\times2$ max pooling in both domains. We favor the faster path per layer and retain the verified program with the lowest median end-to-end latency on the same bitstream.

\section{Shared Four-DSP Dual-Domain Datapath}
\subsection{Cascade-Level Sharing Around a Common $2^{17}$ Boundary}
Sharing DSP multipliers across the two domains requires accommodating both packed INT8 dot products and 25-bit modular multiplication. The key observation is that the two operations admit a common bit-17 boundary. In spatial mode, 17 bits suffice to hold the signed sum of the low fields of two packed products. In NTT mode, the native 17-bit right shift of the DSP48E1 cascade supports the decomposition of a 25-bit operand into 17- and 8-bit fields. This alignment allows both modes to reuse the multipliers and dedicated cascade links without routing intermediate products through lookup-table (LUT) multiplexers.

The array contains 64 four-DSP PEs (256 DSP48E1 slices) in four 16-PE partitions [Fig.~\ref{fig:array}(a)]. Each PE groups four signed $25\times18$ multipliers into two symmetric cascades [Fig.~\ref{fig:pairs}(a)]. Both modes retain the internal registers and dedicated adder links. At each filter position, adjacent PEs combine partial sums over eight input channels in dense spatial mode [Figs.~\ref{fig:array}(b) and~\ref{fig:pairs}(b)]. NTT mode uses the same cascades for split 25-bit modular products [Figs.~\ref{fig:array}(c) and~\ref{fig:pairs}(c)].

At full spatial occupancy, each PE processes four input channels for two pixels per cycle. The resulting eight INT8 MACs per PE yield 512 MACs per cycle, or 194.56~GOPS at 190~MHz. In paired-row NTT mode for $3\times3$ filters, PEs $k$ and $k+8$ ($0\le k<8$) in each partition process columns $(2k,2k+1)$ of rows $j$ and $j+8$, respectively. For other supported shapes, single-row issue activates only the lower eight PEs per partition, giving 64 modular MACs per cycle. For $3\times3$ filters, paired-row issue doubles the rate to 128 modular MACs per cycle. With the full-tile product counts in Table~\ref{tab:kernel}, this gives a theoretical peak of 335.16 direct-equivalent GOPS at 190~MHz.

\subsection{Packed Signed INT8 Dot Products With Pairwise Decoding}
\wide{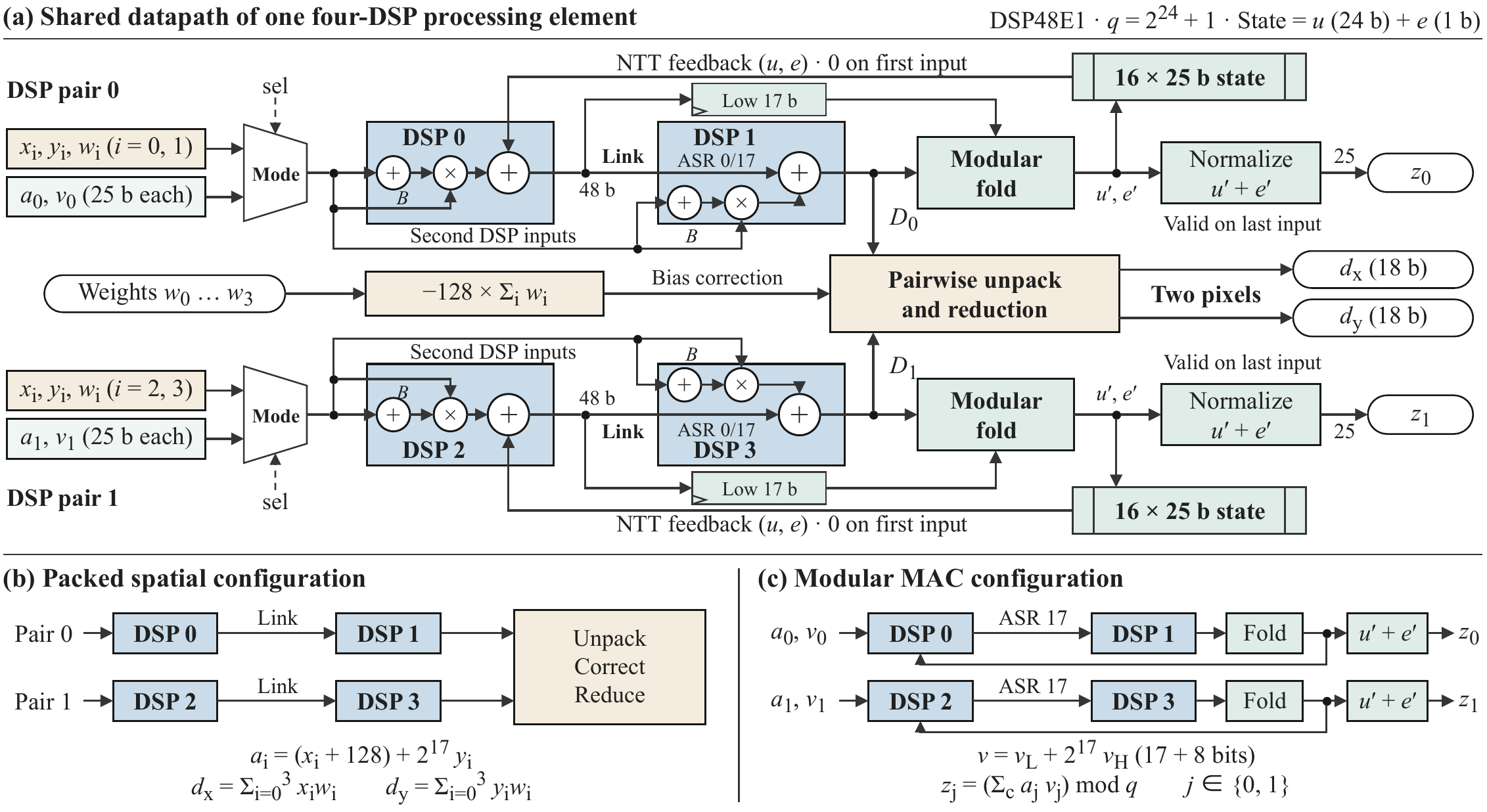}{Four-DSP PE. (a) Each DSP pair reuses both multipliers, the cascade, and the adders across modes. (b) Spatial decoding removes the low-field offset. (c) Modular multiplication uses a 17-bit arithmetic right shift (ASR) and a 1-bit deferred increment.}{fig:pairs}
\fig{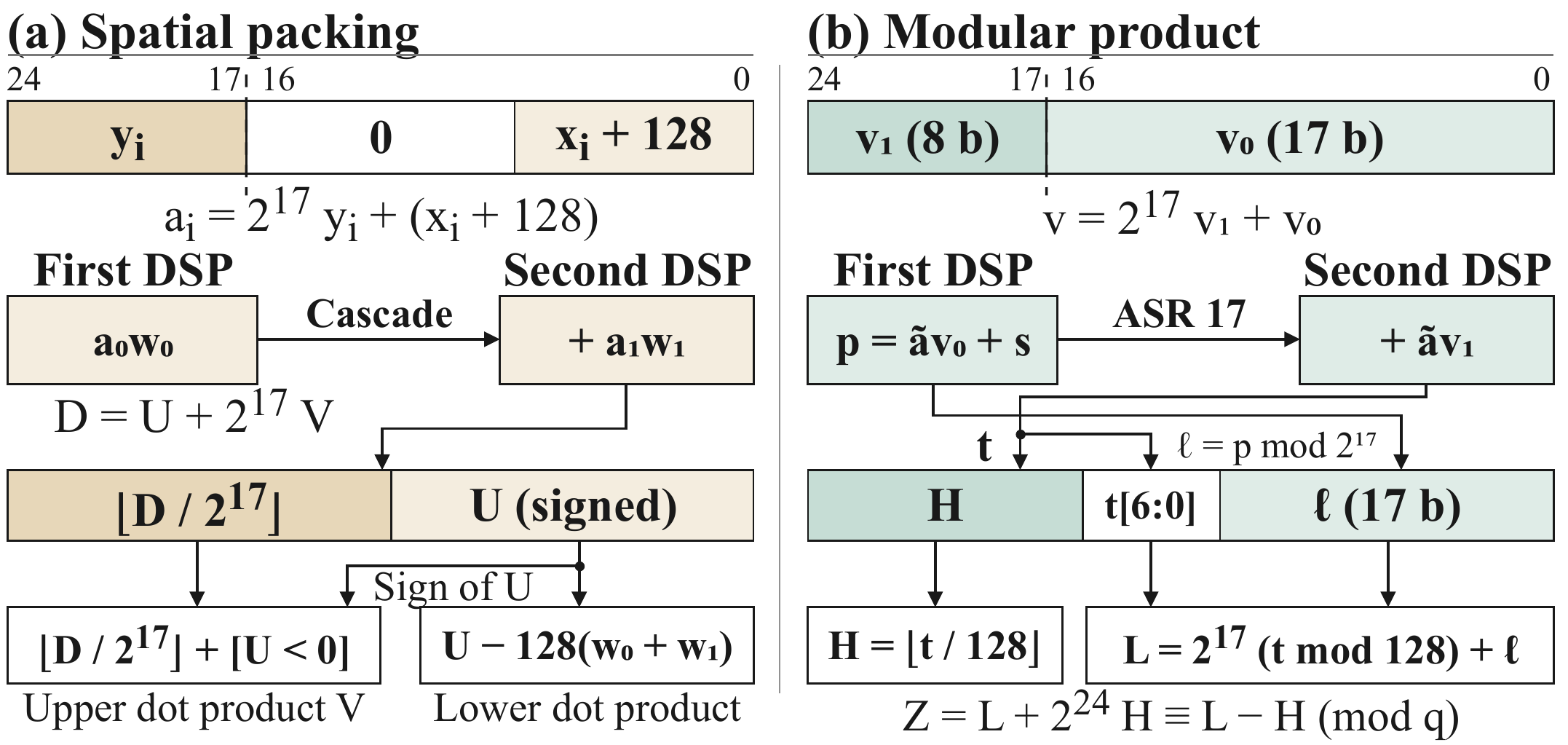}{The common bit-17 boundary in a DSP pair. Spatial mode corrects a borrow between pixel fields. Modular mode preserves the low 17 bits across the arithmetic right shift.}{fig:boundary}
Packing signed INT8 activations $x_i,y_i\in[-128,127]$ into one 25-bit DSP input requires accounting for sign extension from the low field. We separate the fields at bit 17, with radix $b=2^{17}$, and share the signed weight $w_i$ on the 18-bit port. Inverting the sign bit maps $x_i$ to $[0,255]$ [Fig.~\ref{fig:boundary}(a)]. The packed operand is
\begin{equation}
 a_i=b y_i+(x_i+128).
\end{equation}
The packed operand fits a signed 25-bit input even when $y_i=-128$. Summing a two-tap pair $\mathcal P_j=\{2j,2j+1\}$ through one two-DSP cascade produces
\begin{align}
 D_j&=\sum_{i\in\mathcal P_j} a_iw_i=U_j+bV_j,\\
 U_j&=\sum_{i\in\mathcal P_j}(x_i+128)w_i,\quad
 V_j=\sum_{i\in\mathcal P_j} y_iw_i.
\end{align}
Decoding each two-tap pair bounds $U_j$ to $[-65\,280,64\,770]$, within the signed 17-bit range $[-2^{16},\,2^{16}-1]$. Accumulating all four taps before bias removal could overflow 17 bits and corrupt $V_j$. Because an arithmetic right shift $\lfloor D_j/b\rfloor$ yields $V_j-1$ whenever $U_j<0$, the sign bit of the low 17-bit slice provides the exact 1-bit borrow correction for the upper lane. The decoder recovers the four-tap dot products as
\begin{align}
 d_x&=U_0+U_1-128\sum_{i=0}^3 w_i,\\
 d_y&=\sum_{j=0}^1\left(\lfloor D_j/b\rfloor+
 \mathbf 1_{\{U_j<0\}}\right).
\end{align}
A 10-bit adder tree computes $\sum_{i=0}^3w_i$ once. A fixed 7-bit left shift produces the bias correction. For example, $x=(2,-3)$, $y=(4,1)$, and $w=(-2,1)$ give $U_0=-135$ and $\lfloor D_0/b\rfloor=-8$. Adding the borrow correction restores $V_0=-7$. Subtracting $128(-1)$ from $U_0$ recovers the other dot product, also $-7$.

\subsection{Split 25-Bit Modulo-$(2^{24}+1)$ Multiplication and Folding}
For $q=Q+1$ with $Q=2^{24}$, only the residue $Q$ in $[0,Q]$ exceeds the positive range of a signed 25-bit DSP input. Since $Q\equiv-1\pmod q$, we recode $a=Q$ as $\tilde a=-1$ and leave $[0,Q-1]$ unchanged. Both cascade stages accept $\tilde a$ on the signed 25-bit port. At the same boundary $b=2^{17}$, we split $v=v_0+bv_1$ into unsigned 17-bit and 8-bit fields [Fig.~\ref{fig:boundary}(b)]. Given accumulator state $s$, the cascade evaluates
\begin{align}
 p&=\tilde a v_0+s,\qquad \ell=p\bmod b,\\
 t&=\tilde a v_1+\lfloor p/b\rfloor,\qquad
 Z=\ell+bt .
\end{align}
The DSP48E1 cascade implements a 17-bit arithmetic right shift. By Euclidean division, $Z=\tilde a(v_0+bv_1)+s$ holds for either sign of $p$. Combining $\ell$ (17 bits) with the low 7 bits of $t$ forms $L=Z\bmod Q$, while the upper signed bits of $t$ form $H=\lfloor Z/Q\rfloor$. Since $Q\equiv-1\pmod q$, the following fold avoids reconstructing the wide product in fabric logic and requires only a 24-bit subtraction for ordinary values of $H$:
\begin{equation}
 Z=L+QH\equiv L-H\pmod q .
 \label{eq:fold}
\end{equation}
Since $-Q\equiv1\pmod q$, both $H=-1$ and $H=Q$ reduce to $L+1$ and share one increment path.

\fig{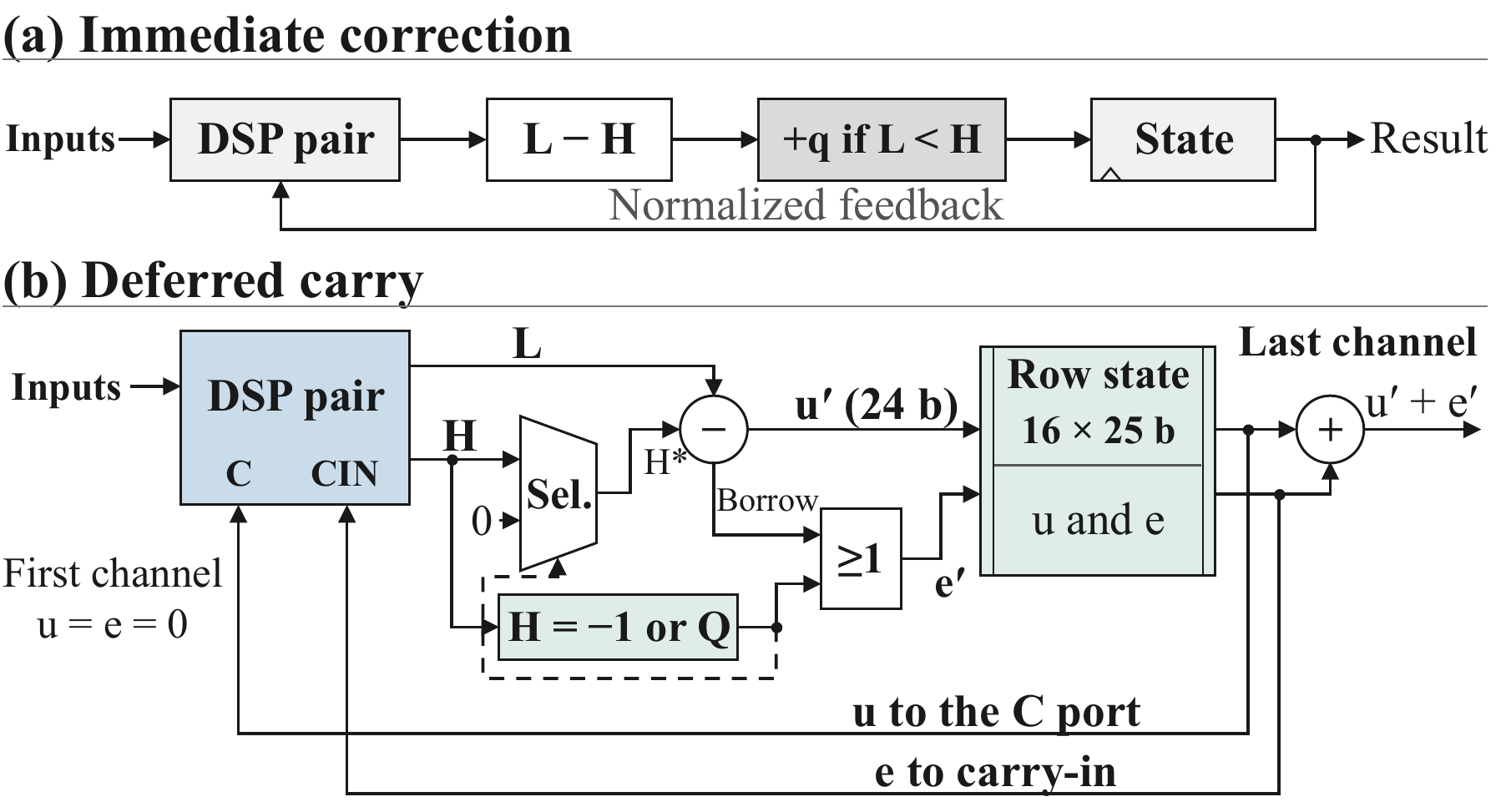}{Modular feedback with (a) immediate and (b) deferred correction. For $H=-1$ or $H=Q$, the endpoint detector forces $H^*=0$ and sets the increment bit.}{fig:carry}
\subsection{Pipelined Modular Accumulation With Deferred 1-Bit Carry}
Immediately normalizing a negative fold $d=L-H$ to $d+q$ places a 24-bit subtraction and a conditional addition in series. The second stage extends the feedback critical path. For $0\le H<Q$, NeoNTT removes the second adder stage by representing the folded residue as $u+e$, with $0\le u<Q$ and $e\in\{0,1\}$ [Figs.~\ref{fig:pairs}(a) and~\ref{fig:carry}]. The encoding is
\begin{equation}
 u=d\bmod Q,\qquad e=\mathbf 1_{\{d<0\}} .
\end{equation}
For $0\le H<Q$ and $d<0$, truncation modulo $Q$ gives $u=d+Q$. The deferred bit $e=1$ supplies the remaining unit in $d+q$. This encoding represents $Q$ as $(Q-1,1)$. For $H\in\{-1,Q\}$, the endpoint detector in Fig.~\ref{fig:carry}(b) instead forces $H^*=0$ and emits $(u,e)=(L,1)$. The first input channel clears feedback. For each subsequent channel, the first DSP adder receives $u$ and accepts $e$ through its carry-in port, sustaining one issue per cycle. The final channel merges the pending increment at retirement.

\section{Exact Ring NTT and Sustained Data Supply}
\begin{table}[!t]\centering
\caption{Pre-bias integer range and centered recovery margin for deployed NTT layers}\label{tab:range}
\footnotesize\setlength{\tabcolsep}{4pt}
\begin{tabular*}{\linewidth}{@{\extracolsep{\fill}}lrrrrr@{}}
\hline
Kernel & Layers & Dot products & $\max|z|$ & \% of $A$ & $A/\max|z|$\\\hline
$3\times3$ & 113 & 1,336,621,056,000 & 978,721 & 11.67 & 8.57\\
$5\times5$ & 8 & 21,110,325,248 & 1,908,784 & 22.75 & 4.39\\
$7\times7$ & 50 & 91,264,000,000 & 1,216,119 & 14.50 & 6.90\\
\hline
\end{tabular*}
\par\smallskip
\parbox{\linewidth}{Offline integer replay covered approximately 1.45 trillion pre-bias dot products across the 13 configurations that used NTT. The minimum observed recovery margin was $4.39\times$.}
\end{table}
\subsection{Exact Integer Recovery and Dynamic-Range Headroom}
\label{sec:recovery}
The channel sum in~\eqref{eq:conv} is computed modulo $q=2^{24}+1$, giving a centered range $[-A,A]$ with $A=2^{23}$. Let $z$ denote the exact pre-bias integer dot product and $r=z\bmod q\in[0,q-1]$. Centered lifting gives $\mathcal L(r)=r$ for $r\le A$ and $r-q$ otherwise. Since $[-A,A]$ contains exactly $q$ consecutive integers,
\begin{equation}
 \mathcal L(z\bmod q)=z\quad\Longleftrightarrow\quad |z|\le A .
 \label{eq:iff}
\end{equation}
Intermediate butterflies and partial sums may wrap freely. Only the final dot product must satisfy~\eqref{eq:iff} before bias addition and requantization.

\subsubsection{Sufficient Conditions for Exact Recovery}
Each test below suffices if it bounds $\lvert z\rvert$ by $A$. Let $P$ sum the positive weights of an output channel and $N$ sum the magnitudes of its negative weights. For inputs in $[L,U]$ ($L\le0\le U$), the static interval is
\begin{equation}
 LP-UN\le z\le UP-LN ,
 \label{eq:box}
\end{equation}
which reduces to $[-127N,127P]$ for post-ReLU inputs in $[0,127]$. The static bound is the largest absolute endpoint across output channels.

When the static bound exceeds $A$, we derive a per-pixel activity limit $S=\max_p\sum_c\lvert x_{pc}\rvert$ from the evaluated inputs. At each kernel position, we maximize $v\cdot x$ for $v=\pm w$ by allocating $S$ in descending order of $|v_i|$. We cap the magnitude at $U$ for $v_i\ge0$ and $-L$ otherwise. We sum the maxima over kernel positions for each sign, then take the largest result over signs and output channels as $B(S)$. To relax the assumption that every pixel simultaneously reaches $S$, we apply the Cauchy--Schwarz inequality using the maximum observed window energy $E_x$ and filter energy $E_w$, each measured as a sum of squares:
\begin{equation}
 |z|\le\sqrt{E_x E_w}.
 \label{eq:energy}
\end{equation}
The activity and energy tests certify all inputs satisfying their respective limits.

For layers where these bounds remain inconclusive, we retain the upper four bits of each activation. Write $x_i=16a_i+b_i$, where $a_i=\lfloor x_i/16\rfloor$ and $0\le b_i\le15$. With $P$ and $N$ as in~\eqref{eq:box}, the resulting interval is
\begin{equation}
 z_4-15N\le z\le z_4+15P,\qquad z_4=16\sum_i a_iw_i .
\end{equation}
For each observed upper-bit pattern, the interval covers every combination of the lower four bits. We compute the additional coarse dot product only during offline verification.

\subsubsection{Range Verification}
We evaluated the dynamic range of 420 convolutional layers across 18 CNN architectures~\cite{szegedy2015going,iandola2016squeeze,ignatov2020pynet}. All $3\times3$ layers and one $5\times5$ layer used one input each. The other 129 used multiple images. The static, activity, and energy bounds successively covered 286, 102, and 18 layers, respectively, achieving a cumulative coverage of 96.67\%. The upper-four-bit test certified the remaining 14 layers on the evaluated inputs. The minimum observed recovery margin was $3.11\times$, occurring in a $7\times7$ convolution.

\fig{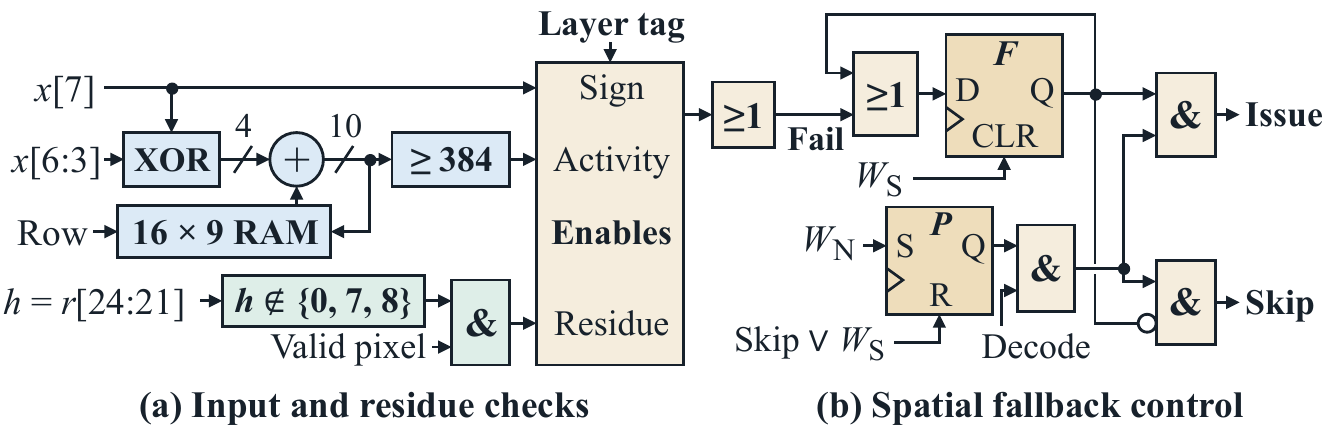}{Range protection across 16 input lanes and eight output lanes. (a) The layer tag enables the required checks. (b) $W_{\mathrm N}$ and $W_{\mathrm S}$ signal completion of NTT and spatial writeback, respectively.}{fig:range}
\subsubsection{Hardware-Assisted Range Checks}
To guarantee exact recovery at runtime, we combine compiler-derived bounds with lightweight hardware checks [Fig.~\ref{fig:range}(a)]. Let $B$ be an upper bound on $|z|$ and $y=\mathcal L(r)$ the centered residue. Any other integer congruent to $r$ modulo $q$ has magnitude at least $q-|y|$. Therefore, exact recovery is guaranteed whenever
\begin{equation}
 \boxed{B+|y|<q}.
 \label{eq:guard}
\end{equation}

The compiler encodes the required checks in each layer descriptor. Of the 171 NTT layer instances in Table~\ref{tab:range}, 87 require no runtime checks and 24 require only an input sign check. For the remaining 60, hardware accepts only residues with $r[24{:}21]\in\{0,7,8\}$. The compiler verifies~\eqref{eq:guard} at the largest accepted magnitude, $|y|=2^{21}+1$. The maximum certified bounds were approximately $0.98A$ without a residue check and $1.57A$ with one, below their respective limits of $A$ and $1.75A$.

For 50 of these instances, the input sign check establishes the required bound through~\eqref{eq:box}. The other 10 accumulate four-bit activity estimates. Let $u(x)$ denote the XOR output in Fig.~\ref{fig:range}(a). The circuit requires $\sum_c u(x_c)<384$ at each pixel. Since $|x|\le8(u(x)+1)$ and $C_i\le192$, the compiler can bound each kernel position using 128 times the sum of the 36 largest weight magnitudes per output channel. The compiler appends a spatial fallback instruction to each protected NTT layer. A sticky flag $F$ records any failed check across tiles [Fig.~\ref{fig:range}(b)]. Once the final NTT write sets $P$, the controller skips the instruction if $F=0$. Otherwise, the shared array recomputes the layer from the preserved input and overwrites its output before the next layer starts, without host intervention.

\subsection{Shared Shift-and-Fold Butterflies and Activation Spectrum Replay}
\fig{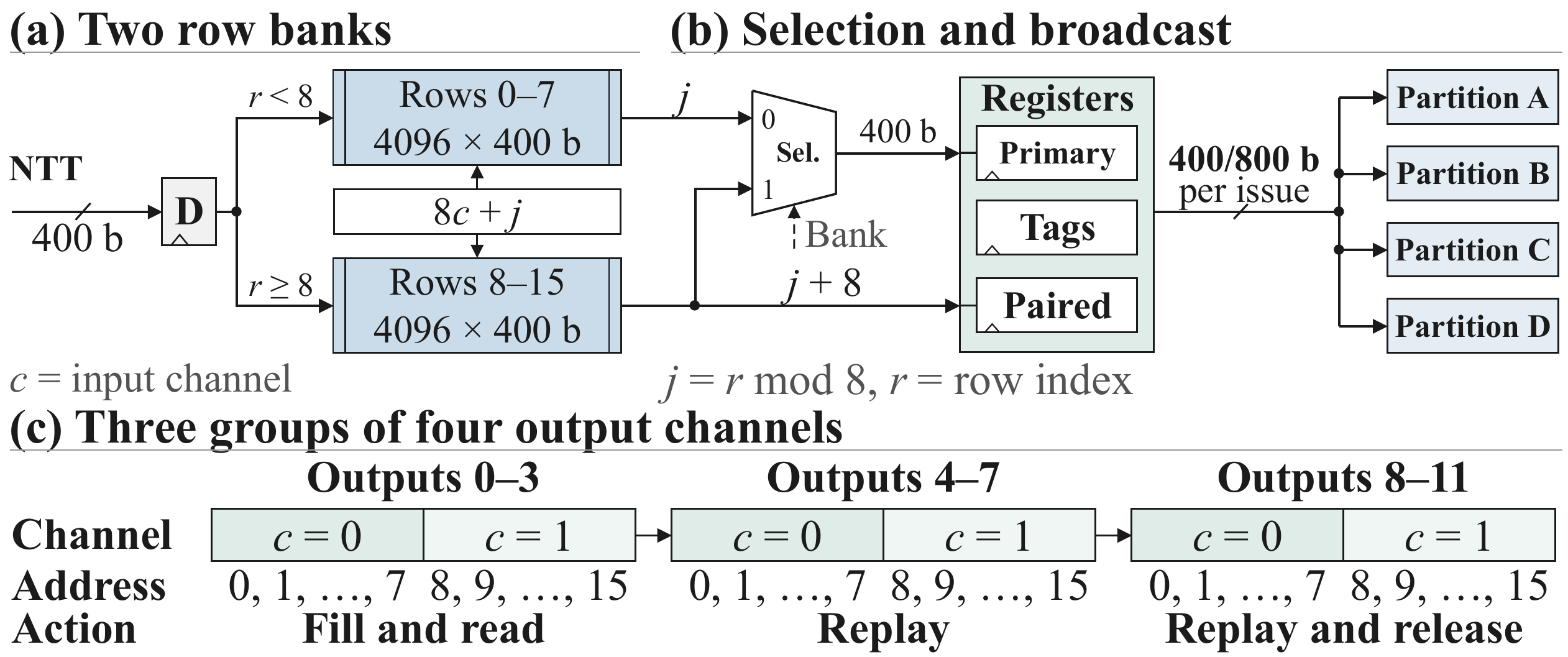}{Activation replay. The two banks deliver rows $j$ and $j+8$ together. In this example, three output groups reuse the spectra of two input channels.}{fig:spectrum}
\wide{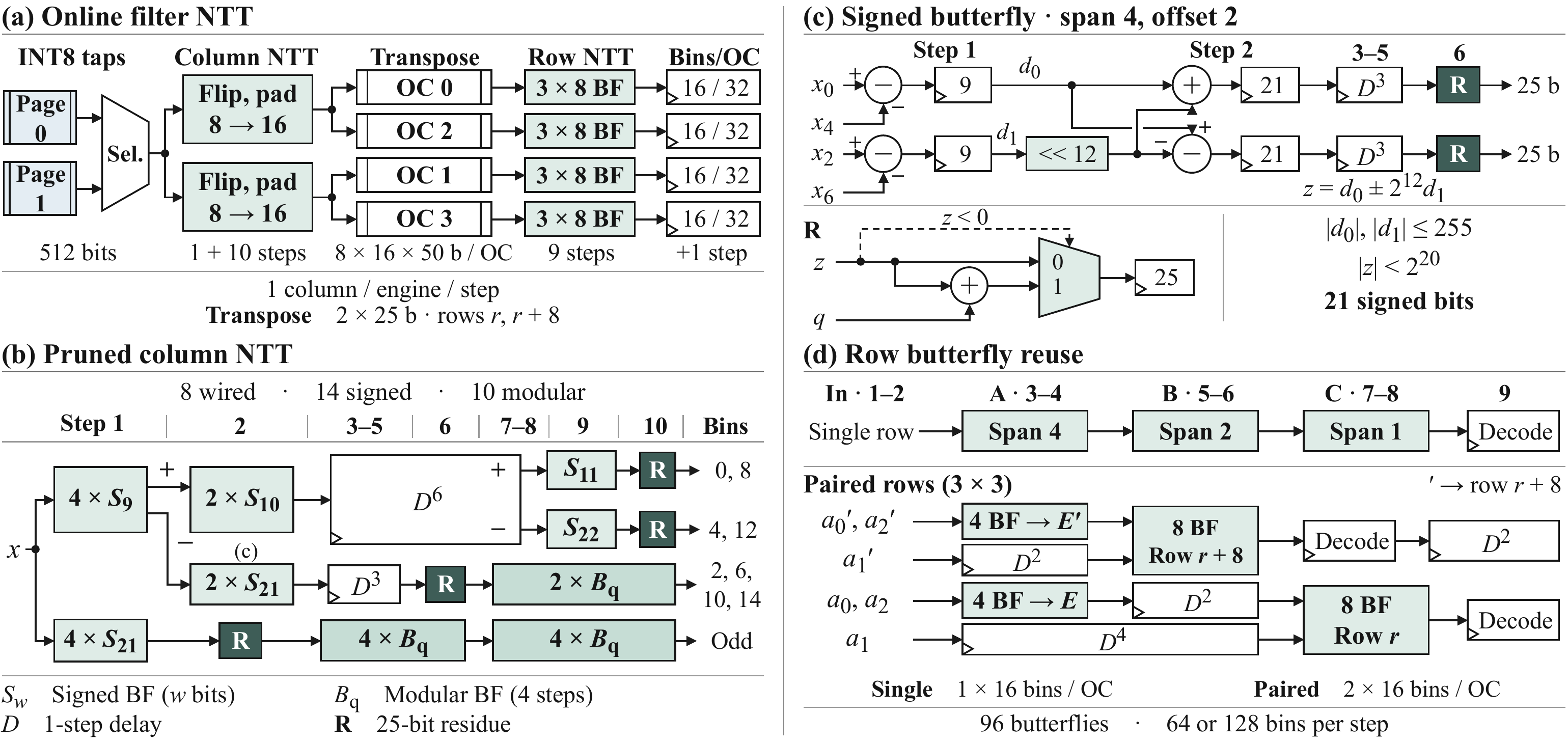}{Online filter transformation. (a) Two column engines feed four row engines through banked transpose storage. (b) Pruned column pipeline. (c) A difference butterfly at span 4, offset 2, followed by conversion to a canonical residue. (d) The same 24 butterflies per output channel process one wide-kernel row or two $3\times3$ rows per step.}{fig:weights}
In NTT mode, the four partitions compute four output channels per group. All $G=\lceil C_o/4\rceil$ groups use the same input tile with different filters. Caching the activation spectra reduces forward transforms per tile from $C_iG$ to $C_i$ (Fig.~\ref{fig:spectrum}). A four-stage pipeline with 32 radix-2 butterflies serves both transform dimensions and directions. Multiplication by $\omega^s$ shifts by $3s$ bits and folds overflow above bit 23 with reversed sign. A 16-bank transpose store maps $(r,c)$ to bank $r\oplus c$ for conflict-free access. The inverse pass applies the normalization in~\eqref{eq:normalization} before centered lifting.

During the first output group, the engine streams each spectrum to the array and caches rows 0--7 and 8--15 in separate 400-bit banks. In paired-row mode, subsequent groups read rows $j$ and $j+8$ at a common address. The banks broadcast both rows to all four partitions at 800 bits per cycle.

\subsection{Zero-DSP Online Filter Transformation}
All four partitions receive the same activation rows but require distinct filter rows. For a $3\times3$ INT8 filter, a packed spectrum requires $50\times$ the storage of the 16-byte compact format ($4\times4$ aligned), rising to $64\times$ with 32-bit alignment. NeoNTT fetches compact filters and transforms them on chip at up to 128 coefficients per cycle in paired-row mode. Power-of-two twiddles allow shifts and modular folding to implement the datapath in soft logic without DSP multipliers.

We exploit zero padding to reduce the number of column engines and simplify their butterflies. Switching the connections between row butterflies lets the same units process different kernel sizes.

\subsubsection{Matching Column and Row Rates}
Only the first $K_w$ columns of a padded filter can be nonzero. The column NTT can skip all-zero columns because their spectra are zero. Each active column can populate all 16 frequency rows, so the row engines must process every row. We use two column engines and four row engines [Fig.~\ref{fig:weights}(a)]. Each column engine alternates between two output channels at one column per cycle. Each channel has a dedicated row engine. For $3\times3$ filters, four aligned column slots per channel and two rows per cycle balance the two passes at eight cycles each. For $8\times8$ filters, both passes take 16 cycles. Extra column engines would therefore leave steady-state throughput unchanged. Double-buffered transpose storage overlaps the two passes using eight XOR-addressed distributed-RAM banks per channel.

\subsubsection{Pruned Column Arithmetic and Row-Butterfly Reuse}
Each padded 16-point column has at most eight nonzero taps. After bit reversal, each first-stage butterfly pairs a tap with zero and reduces to wiring. We propagate the INT8 input range through the remaining 24 butterflies to determine the minimum signed width at each node [Fig.~\ref{fig:weights}(b)--(c)]. Fourteen butterflies use signed widths from 9 to 22 bits. The other ten require modular reduction. Retaining these widths until conversion to a residue reduces pipeline alignment storage per column engine from 900 to 492 register bits.

The transpose pages feed each row engine one wide-kernel row or two $3\times3$ rows. Wide kernels chain stages A, B, and C to output 16 bins [Fig.~\ref{fig:weights}(d)]. For $3\times3$ filters, only three columns are active. Two halves of stage A combine columns 0 and 2 for two rows. Stages B and C then run in parallel to incorporate column 1. Across four channels, the same 96 butterflies deliver 64 or 128 bins per cycle.

\begin{table}[!t]
\centering
\caption{Filter generator utilization and timing under out-of-context synthesis (Vivado 2021.2, XC7Z100-2, 190~MHz)}
\label{tab:filtergen}
\footnotesize
\begin{tabular*}{\linewidth}{@{\extracolsep{\fill}}lcrrrc@{}}
\hline
Arithmetic & Col.$\times$Row & LUTs & FFs & WNS (ns) & First output$^{a}$\\
\hline
Direct & $4\times4$ & 74,496 & 95,899 & $+2.125$ & 26 / 33\\
Direct & $2\times4$ & 60,900 & 80,668 & $+2.224$ & 30 / 41\\
Optimized & $4\times4$ & 29,027 & 43,437 & $+2.439$ & 26 / 33\\
\textbf{Optimized} & $2\times4$ & \textbf{22,892} & 37,162 & $+2.439$ & 30 / 41\\
\hline
\end{tabular*}
\par\smallskip
\parbox{\linewidth}{All designs use zero DSPs and zero block RAMs. FF denotes flip-flop and WNS denotes worst negative slack. $^{a}$Cycles from first input to first output in stall-free register-transfer-level (RTL) simulation for $3\times3$ and $8\times8$ kernels, respectively.}
\end{table}

\subsubsection{Area and Throughput}
Butterfly pruning, narrower intermediate values, and row-butterfly reuse account for most of the LUT savings in Table~\ref{tab:filtergen}. Sharing the column engines brings the total reduction to 69.27\% relative to the direct four-column design. All four designs matched the reference outputs in RTL simulation. Column sharing increases first-output latency without reducing steady-state throughput.

\fig{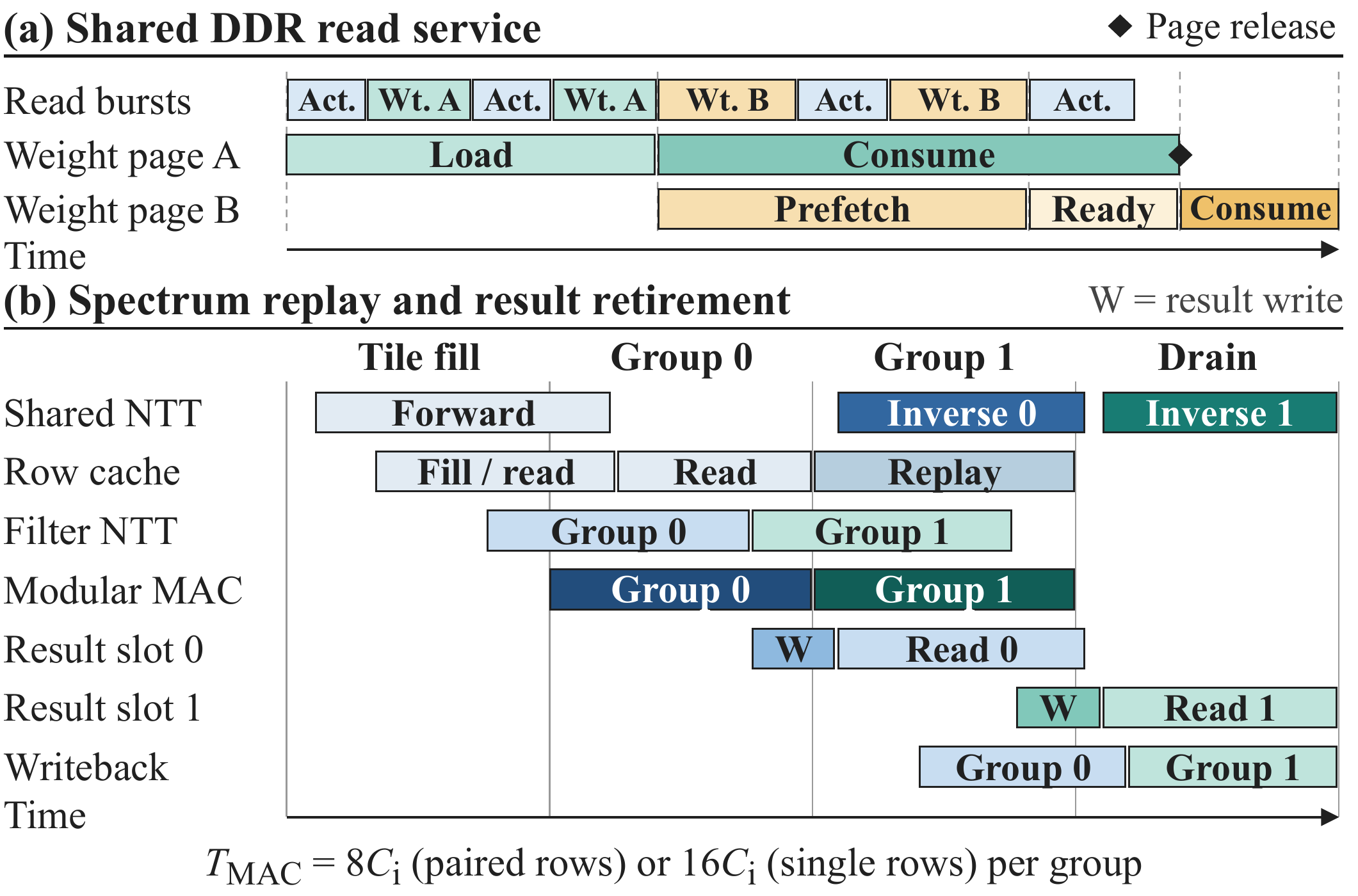}{Overlapped supply and computation. (a) Activation and weight bursts share the DDR3 read port. (b) Replay frees the transform engine to drain completed results.}{fig:schedule}
\subsection{Two-Level Overlap of Supply, Compute, and Retirement}
Sustaining array throughput requires overlapping compact filter supply within each group and result retirement across successive groups of the same tile (Fig.~\ref{fig:schedule}).

Within a group, activations and compact weights share the DDR3 read port [Fig.~\ref{fig:schedule}(a)]. Double buffering lets the controller prefetch the next weight block while the generator consumes the active page. It can also retain filters across adjacent image tiles. If either operand stalls, both issue pointers pause in lockstep so the array always receives matched activation and filter rows.

All output channel groups of a tile share its activation spectra. Only the first group requires forward transforms of the activations. Later groups replay cached spectra, freeing the shared engine to invert the preceding group's results while the PE array computes the current group [Fig.~\ref{fig:schedule}(b)]. Double buffering lets the engine read one result buffer while the array writes the other. Each result buffer uses distributed RAM (LUTRAM) to store four complete output spectra. As $C_i$ increases, the array spends more cycles accumulating each group, leaving more time to hide the four inverse transforms.

\section{Experimental Evaluation and Ablations}
\subsection{Platform, Timing Boundaries, and Post-Route Resources}
Our Xilinx Zynq-7000 XC7Z100-2 implementation meets timing at 190~MHz with a post-route WNS of $+0.048$~ns. All tests use batch size one. The NTT datapath, filter generator, and buffers use 37,041 LUTs, 89 BRAM36 equivalents, and no extra DSPs (Fig.~\ref{fig:res}). ``Other logic'' includes the spatial reader, DMA engine, AXI interconnects, and DDR3 controller. The scratchpad, input pages, and weight pages together account for nearly 90\% of the BRAM in this category. Outside the array, 143 DSPs support requantization (64), output postprocessing (32), elementwise operations (32), pooling (8), writeback (2), and input and tile control (5). An on-chip cycle counter times all programmable-logic (PL) operators and interlayer DDR3 transfers from launch to final writeback, excluding input loading, verification readback, and host postprocessing. We report the median of at least three consecutive board runs per program. Vivado estimates average post-route on-chip power from full-inference switching activity recorded by Verilator in Switching Activity Interchange Format (SAIF).
\fig{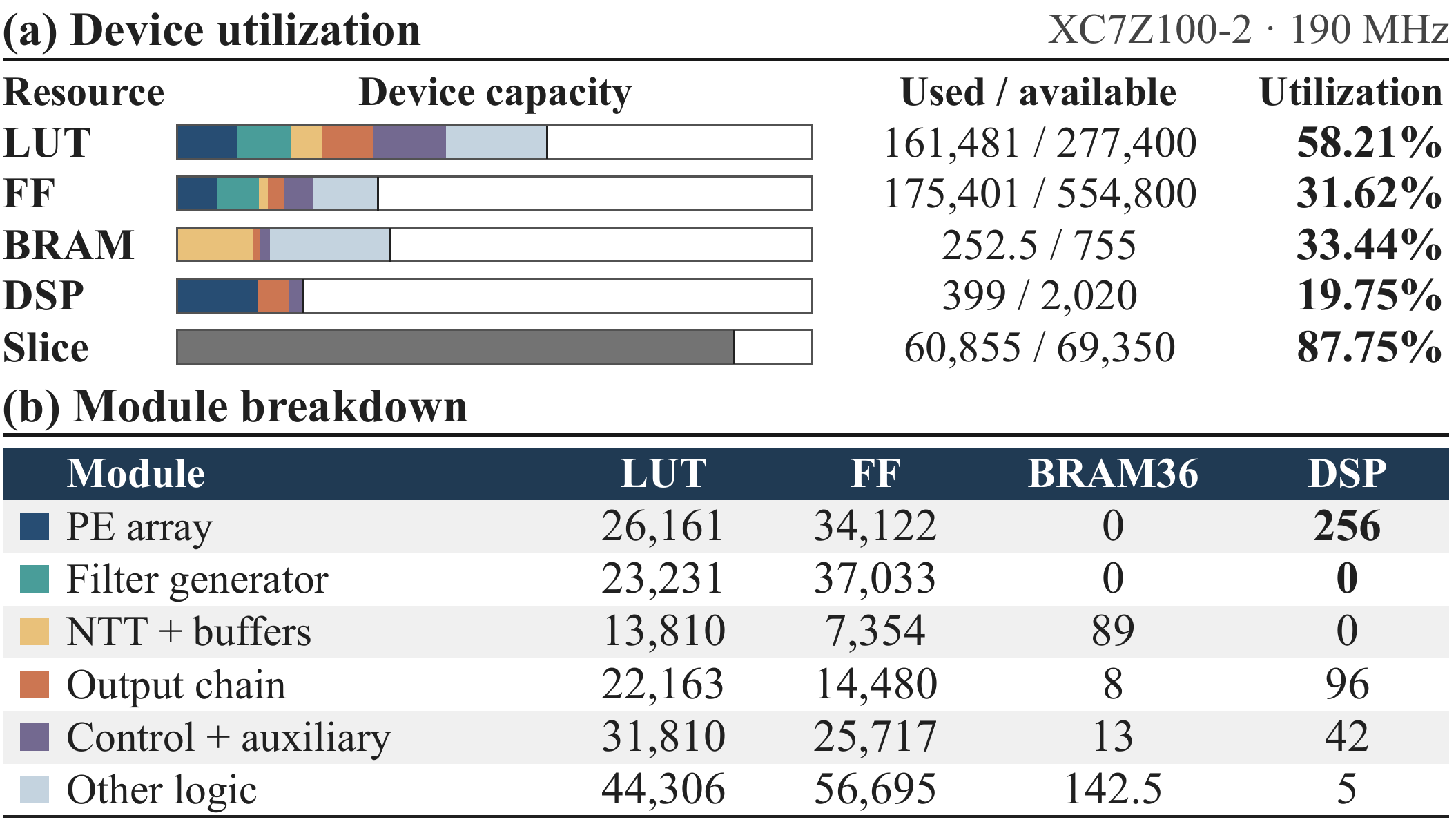}{Post-route utilization at 190~MHz. (a) Colors identify the modules in (b). The gray bar shows slice occupancy. BRAM counts use 36-kbit equivalents.}{fig:res}

In out-of-context synthesis on the XC7Z100-2, the range checks added 350 LUTs and 30 flip-flops. Automatic recovery required an additional 48 LUTs and seven flip-flops. Neither required additional DSPs or block RAMs.

\subsection{From Shared Multipliers to Network Speedup}
\begin{table}[!t]\centering
\caption{Performance Modeling Under a Fixed DSP Budget}\label{tab:abl}
\footnotesize
\setlength{\tabcolsep}{3pt}
\begin{tabular*}{\linewidth}{@{\extracolsep{\fill}}lcr@{}}
\hline
DSP allocation & Spatial/NTT & Throughput loss\\
\hline
Equal partition & 128/128 & 30.12\%--36.63\%\\
Best common partition & 240/16 & 21.86\%--25.11\%\\
Spatial-only & 256/0 & 21.75\%\\
Shared array & Reconfigurable & Reference\\
\hline
\end{tabular*}\par
\smallskip
\parbox{\linewidth}{Loss is one minus the geometric mean of fixed-to-shared throughput ratios across eight configurations. For 256/0, the model predicts a 21.75\% loss. Continuous board measurements give 22.38\%. Ranges assume maximum or zero overlap of extra issue cycles outside paired-row NTT. The NTT width model has a 2.24\% in-sample mean absolute percentage error (MAPE) on three RTL cases.}
\end{table}
\fig{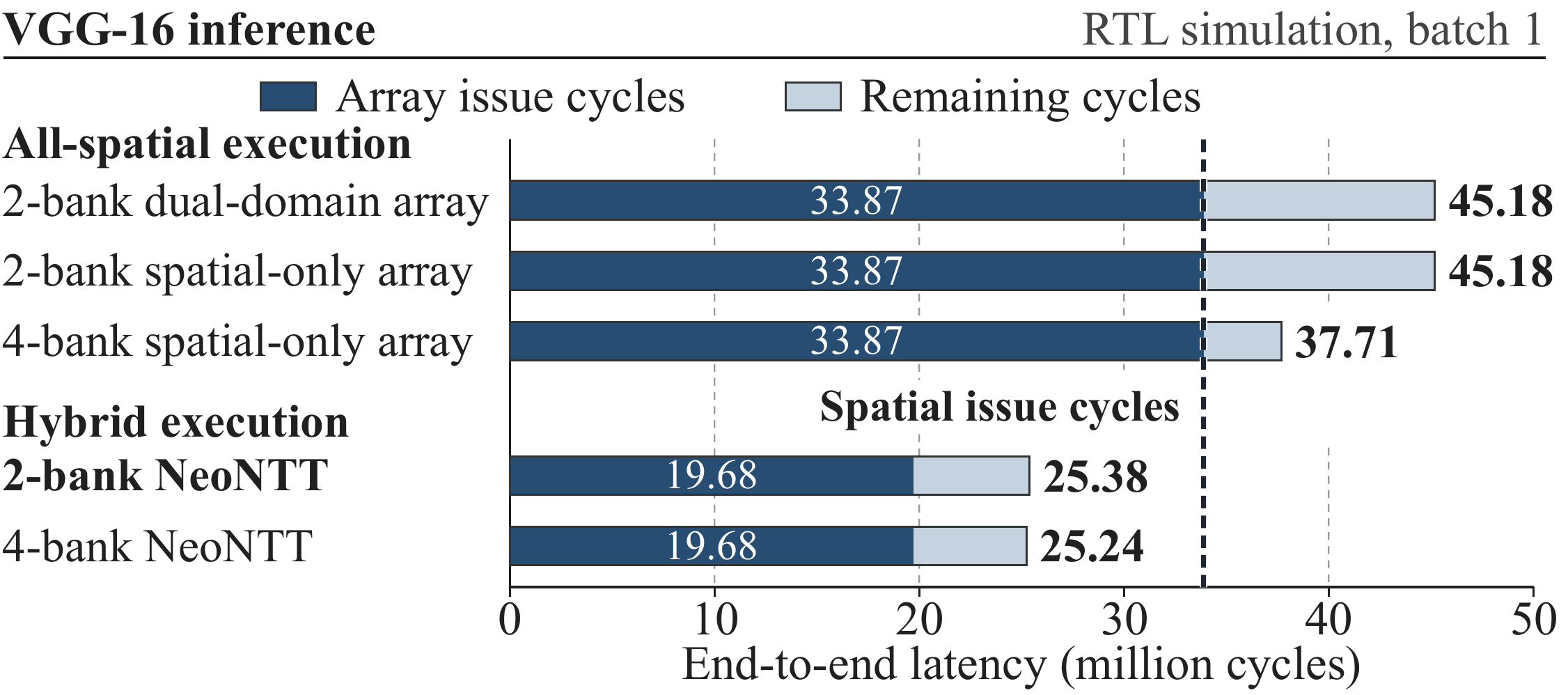}{Sensitivity of VGG-16 inference to spatial input bandwidth in RTL simulation. All configurations use 256 array DSPs and the same external memory model. Dark segments indicate array issue cycles. The dashed line marks the spatial issue count under the evaluated mapping.}{fig:ablation}
Under a fixed budget of 256 array DSPs, we evaluate the hardware cost and performance benefits of NTT support. We quantify this tradeoff using post-route LUT and block RAM utilization, array issue cycles from RTL simulation, and measured whole-network throughput. Table~\ref{tab:abl} compares fixed and shared DSP allocations. Fig.~\ref{fig:ablation} examines whether the performance gains on VGG-16 persist when the spatial input bandwidth increases.

\subsubsection{Shared Versus Separate Multipliers}
At identical issue rates and pipeline latency, sharing reduces the DSP count per PE from eight to four at the cost of 71 additional LUTs and four flip-flops. Both designs meet the 190~MHz timing constraint after routing.

Although NTT reduces multiplication counts, its execution time also depends on multiplier parallelism. Under a fixed DSP budget, enlarging the NTT array reduces the throughput of spatial operations, including $1\times1$ convolutions. Conversely, insufficient NTT parallelism can offset its arithmetic savings. This tradeoff varies across networks with different layer compositions.

We evaluated 15 fixed DSP splits in steps of 16 DSPs (Table~\ref{tab:abl}). For each split, the model adjusts measured execution segments for DSP width and activation spectrum replay, then remaps the layers. Among splits with DSPs in both domains, 240/16 gave the highest geometric mean throughput. All layers then mapped to the spatial domain, leaving the 16 NTT DSPs idle. We therefore used the stronger 256/0 allocation as the spatial baseline, with all 256 array DSPs available for spatial execution. Against this baseline, the model predicts a geometric mean speedup of $1.278\times$ for the shared array. The measured speedup across the same eight configurations is $1.288\times$. The per-configuration speedup predictions have a MAPE of 1.02\%. The largest error (7.06\% on RepVGG-A0) partly reflects differences in spatial tiling.

\begin{table}[!t]\centering
\caption{Layer cycles for spatial and NTT execution. Speedup is the ratio of spatial to NTT cycles. $C_i=C_o=C$.}\label{tab:cross}
\footnotesize
\begin{tabular*}{\linewidth}{@{\extracolsep{\fill}}lrrrrr@{}}
\hline
Kernel & $C$ & Output$^{*}$ & Spatial & NTT & Speedup\\\hline
\multicolumn{6}{l}{\emph{Kernel size at fixed output and channel count (RTL)}}\\
$3\times3$ &128& $10^2$ &47,361&37,159&1.275\\
$5\times5$ &128& $10^2$ &130,112&69,205&1.880\\
$7\times7$ &128& $10^2$ &253,889&69,325&3.662\\\hline
\multicolumn{6}{l}{\emph{Tile fill at fixed kernel and channel count (RTL)}}\\
$3\times3$ &64& $14^2$ &17,059&10,969&1.555\\
$3\times3$ &64& $13^2$ &15,868&10,936&1.451\\\hline
\multicolumn{6}{l}{\emph{Output required by the next layer (board)}}\\
$3\times3$ &64& $10^2$ &12,497&11,220&1.114\\
$3\times3$ &64& $5^2$ pooled &12,463&12,784&0.975\\
\hline
\end{tabular*}
\par\smallskip\raggedright
$^{*}$Spatial size of the delivered tensor. The pooled case applies $2\times2$ max pooling to the same $10\times10$ convolution output.
\end{table}
\subsubsection{Spectral Supply and Data Reuse}
NeoNTT transforms compact filters on chip. The 24 NTT layers in ResNet-34 have equal input and output channel counts (6 layers at 64 channels, 7 at 128, and 11 at 256). Storing full $16\times16$ spectra for these layers would increase total network weight storage from about 28~MB to 702~MB with packed 25-bit coefficients or 895~MB with 32-bit alignment.

For a 64-channel $3\times3$ convolution, paired-row issue reduced RTL execution time from 20,440 to 12,762 cycles. Pipeline startup limited the gain at low channel counts. With 16 output groups, activation spectrum replay reduced transform and cache subsystem latency from 33,296 to 9,761 cycles by eliminating repeated forward transforms.

In VGG-16 RTL simulations, retaining weights across tiles reduced NTT weight reads by 18.04\% but shortened convolution latency by only 2.73\% because many transfers already overlapped computation. Aggressive weight prefetching could even increase latency by competing with activation reads for DDR3 bandwidth [Fig.~\ref{fig:schedule}(a)]. Double buffering hid inverse-transform latency mainly at low input channel counts [Fig.~\ref{fig:schedule}(b)]. At higher channel counts, the reduction across input channels took long enough to hide this delay.

\begin{table*}[!t]\centering
\caption{Board cycles and hybrid speedups on one bitstream. Best Fixed uses the faster of All-Spatial and All-Eligible-NTT for each configuration.}\label{tab:route}
\footnotesize
\begin{tabular*}{\linewidth}{@{\extracolsep{\fill}}llrrrrrr@{}}
\hline\noalign{\smallskip}
Network & Input & \shortstack{Hybrid NTT\\layers} & All-Spatial & All-Eligible-NTT & \shortstack{Profile-Guided\\Hybrid} & \shortstack{Speedup vs.\\All-Spatial} & \shortstack{Speedup vs.\\Best Fixed}\\\hline
VGG-16 & $224^2$ & 12 & 46,645,899 & 27,819,564 & 27,650,585 & 1.687 & 1.006\\
ResNet-34 & $224^2$ & 24 & 11,696,612 & 9,649,677 & 8,355,121 & 1.400 & 1.155\\
OpenPose & $496\times 368$ & 66 & 444,519,290 & 269,791,255 & 269,282,606 & 1.651 & 1.002\\
VGG-11 & $224^2$ & 7 & 25,900,439 & 17,180,969 & 16,476,476 & 1.572 & 1.043\\
RepVGG-A0 & $112^2$ & 4 & 1,553,134 & 1,666,346 & 1,335,928 & 1.163 & 1.163\\
Inception-v3 & $299^2$ & 13 & 27,620,011 & 38,833,098 & 26,452,610 & 1.044 & 1.044\\
YOLOv5n & $320^2$ & 2 & 3,274,298 & 3,337,066 & 3,255,700 & 1.006 & 1.006\\
YOLOv5n & $640^2$ & 5 & 12,422,670 & 12,398,622 & 12,246,306 & 1.014 & 1.012\\
\hline
\multicolumn{6}{r}{\textbf{Geometric mean speedup of profile-guided hybrid execution}} & \textbf{1.288} & \textbf{1.052}\\
\hline
\end{tabular*}
\end{table*}
\subsubsection{Sensitivity to Spatial Input Bandwidth}
Input bandwidth can limit spatial throughput. We varied it in VGG-16 RTL simulations to assess dual-domain speedup, keeping the PE array size and external memory model fixed (Fig.~\ref{fig:ablation}).

With or without NTT logic, two-bank spatial inference took 45.18M cycles. Four banks reduced input stalls, cutting the total to 37.71M while array issue cycles remained at 33.87M.

By contrast, NTT reduced two-bank NeoNTT's issue count to 19.68M cycles. Four banks cut the total only slightly (25.38M to 25.24M). At fixed mapping and issue width, two-bank NeoNTT uses 25.1\% fewer cycles overall even if we exclude all spatial non-issue cycles (rounded counts).

\subsection{Layer Geometry and Output Costs in Domain Selection}
\label{sec:crossover}
For the $3\times3$ convolution in Table~\ref{tab:cross} ($C=128$, $10\times10$ output), spatial execution would take fewer cycles than NTT at full utilization. However, the spatial array processes eight horizontally adjacent pixels in parallel. Each row therefore requires two groups, limiting lane utilization to 62.5\%. This raises the spatial issue count from the ideal 28,800 to 46,080 cycles, exceeding the total NTT cycle count. Larger kernels yield greater speedups because spatial work grows with kernel area while NTT still requires 256 products per channel pair.

For $C_i=C_o=C$, activation and inverse transforms scale as $O(C)$, while convolution scales as $O(C^2)$. More channels thus amortize the transform cost. We tested 18 channel counts on the FPGA for $3\times3$ convolution with a $10\times10$ output. NTT first outperformed spatial execution at 48 channels ($1.034\times$). Max pooling shifted the crossover to 72 channels ($1.027\times$). Spatial execution fuses pooling, whereas NTT writes the unpooled tensor to DDR3 and reads it back.

\subsection{Whole-Network Routing Policies on a Single Bitstream}
We tested all three policies on one bitstream with a two-bank spatial reader (Table~\ref{tab:route}). Within each configuration, we held the INT8 inputs and weights fixed. All-Spatial uses all 256 array DSPs. Best Fixed selects the faster fixed policy for each network configuration, whereas hybrid execution selects a domain per layer (Section~\ref{sec:selection}). Hybrid execution was fastest in all eight configurations, with geometric mean speedups of $1.288\times$ over All-Spatial and $1.052\times$ over Best Fixed. The spread across three runs was below 0.05\% of the median for each program.

RepVGG-A0 and ResNet-34 gained most over Best Fixed [Fig.~\ref{fig:rates}(b)]. On Inception-v3, strip kernels require few spatial products but full transforms. Applying NTT to every eligible layer increased latency by about 41\% over All-Spatial. Keeping strip convolutions in the spatial domain let hybrid execution outperform both fixed policies.

\begin{table*}[!t]\centering
\caption{Batch-one board performance on one bitstream. Throughput is in direct-equivalent GOPS. NTT share is the fraction of convolution MACs assigned to NTT.}\label{tab:net}
\footnotesize
\begin{tabular*}{\linewidth}{@{\extracolsep{\fill}}llrrrrrr@{}}
\hline\noalign{\smallskip}
Network & Input & NTT layers & NTT share (\%) & Convolutions & NTT subset & Continuous network & Frames/s\\\hline
\multicolumn{8}{l}{\emph{Classification across input resolutions and backbone architectures}}\\
Inception-v3 & $160^2$ & 13 & 42.7 & 94.17 & 143.10 & 73.00 & 28.53\\
Inception-v3 & $299^2$ & 13 & 37.7 & 104.81 & 187.33 & 82.07 & 7.18\\
ResNet-34 & $224^2$ & 24 & 75.7 & 177.03 & 267.74 & 166.63 & 22.74\\
ResNet-50 & $224^2$ & 11 & 31.1 & 70.03 & 266.53 & 65.60 & 8.02\\
AlexNet & $224^2$ & 5 & 100.0 & 217.84 & 217.84 & 58.13 & 40.70\\
VGG-16 & $224^2$ & 12 & 99.4 & 281.80 & 288.62 & 212.61 & 6.87\\
VGG-11 & $224^2$ & 7 & 98.8 & 289.21 & 305.17 & 175.49 & 11.53\\
\hline
\multicolumn{8}{l}{\emph{Frame rate in compact classifiers and object detection}}\\
RepVGG-A0 & $112^2$ & 4 & 18.7 & 108.72 & 234.88 & 99.45 & 142.22\\
MobileNetV1 & $224^2$ & 0 & 0.0 & 42.94 & --- & 42.01 & 36.94\\
MobileNetV2 & $224^2$ & 0 & 0.0 & 41.66 & --- & 39.05 & 64.91\\
MobileNetV3-Large & $224^2$ & 0 & 0.0 & 36.25 & --- & 28.52 & 65.83\\
ShuffleNetV2 1.0 & $224^2$ & 0 & 0.0 & 42.03 & --- & 14.01 & 48.33\\
SqueezeNet 1.1 & $224^2$ & 8 & 53.7 & 80.91 & 222.26 & 59.47 & 85.16\\
YOLOv5n & $320^2$ & 2 & 5.3 & 73.38 & 147.75 & 65.19 & 58.36\\
YOLOv5n & $640^2$ & 5 & 13.2 & 78.08 & 199.56 & 69.32 & 15.51\\
\hline
\multicolumn{8}{l}{\emph{Large-kernel pose estimation and image reconstruction}}\\
OpenPose & $496\times 368$ & 66 & 95.6 & 264.60 & 280.74 & 258.55 & 0.71\\
SRCNN 9-5-5 & $128^2$ & 1 & 89.1 & 108.83 & 190.71 & 108.84 & 70.34\\
\hline
\end{tabular*}
\par\smallskip\raggedright
For \emph{Convolutions} and \emph{NTT subset}, we divide the total direct-equivalent operation count by the sum of the individually measured layer times. The two columns cover all convolutions and only those mapped to NTT, respectively. \emph{Continuous network} uses the median time of uninterrupted whole-network runs.\par
SRCNN uses synthetic weights for timing. All other configurations use pretrained weights.
\end{table*}
\subsection{Network Performance Across Application Workloads}
\fig{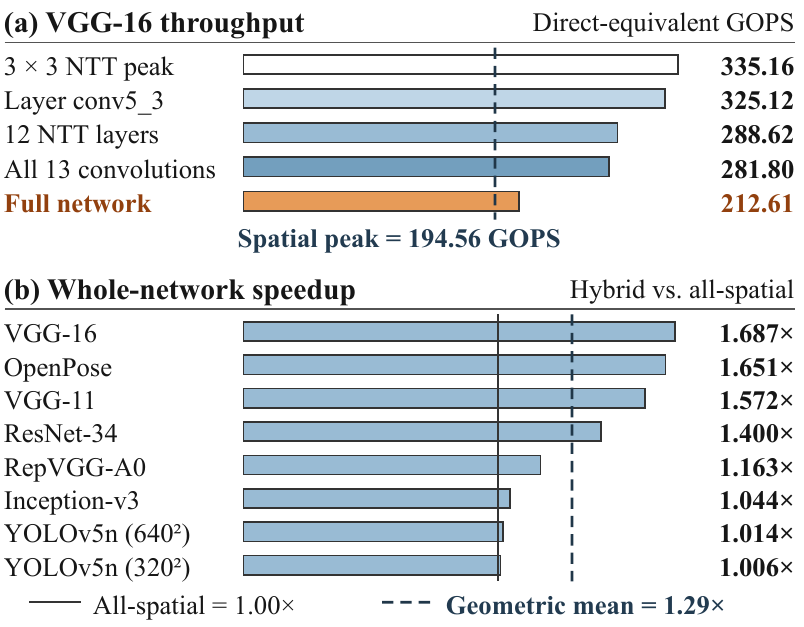}{(a) VGG-16 throughput from the theoretical $3\times3$ NTT peak to continuous inference. (b) Whole-network speedup for the eight configurations in Table~\ref{tab:route}. The solid and dashed lines in (b) mark the all-spatial baseline and geometric mean, respectively.}{fig:rates}
Across the eight configurations in Table~\ref{tab:route}, the NTT share of convolution MACs ranges from 5.3\% to 99.4\%. Table~\ref{tab:net} reports batch-one performance for 17 configurations of 15 networks on the same bitstream. Dense convolutions favor NTT in VGG-16, VGG-11, and OpenPose. ResNet-50 uses more pointwise convolutions than ResNet-34~\cite{he2016deep}, reducing its NTT share.

VGG-16 throughput drops at the classifier [Fig.~\ref{fig:rates}(a)]. Its FC layers account for few MACs but consume over half the DDR3 read beats, making bandwidth the bottleneck~\cite{williams2009roofline}. The drop is larger in AlexNet~\cite{krizhevsky2012imagenet}. OpenPose has no FC head and retains nearly all its convolution throughput. Continuous inference on VGG-16 and OpenPose exceeds the spatial peak of 194.56~GOPS by 9.3\% and 32.9\%, respectively.

The tested MobileNet and ShuffleNet models run entirely in the spatial domain. MobileNetV2~\cite{sandler2018mobilenetv2} and MobileNetV3-Large both exceed 60~frames/s. YOLOv5n and SRCNN use NTT for only a few layers.

\begin{table}[!t]\centering
\caption{ImageNet-1K top-1 accuracy before and after INT8 quantization}\label{tab:accuracy}
\footnotesize
\begin{tabular*}{\linewidth}{@{\extracolsep{\fill}}lrrr@{}}
\hline\noalign{\smallskip}
Network & FP32 (\%) & INT8 (\%) & Loss (pp)\\\hline
VGG-16 & 71.59 & 71.42 & 0.16\\
ResNet-34 & 73.25 & 73.12 & 0.13\\
ResNet-50 & 76.12 & 75.86 & 0.27\\
MobileNetV2 & 71.84 & 70.84 & 1.00\\
\hline
\end{tabular*}
\par\smallskip\raggedright
Loss is calculated from unrounded accuracies.
\end{table}
\begin{table*}[!t]\centering
\caption{FPGA CNN accelerators by execution scope}\label{tab:sota}
\scriptsize\renewcommand{\arraystretch}{1.06}\setlength{\tabcolsep}{0.8pt}
\begin{tabular*}{\linewidth}{@{\extracolsep{\fill}}llllrllrrrrrr@{}}
\hline\noalign{\smallskip}
Architecture & Venue, Year & Workload & Device & MHz & Bits & Batch & DSPs & GOPS & \shortstack{GOPS/\\DSP} & \shortstack{GOPS/\\DSP/GHz} & kLUT & \shortstack{GOPS/\\kLUT}\\\hline
\multicolumn{13}{l}{\textit{Measured single-layer convolution peak on board}}\\
NeoNTT & This work & VGG-16 conv5\_3 (PL) & XC7Z100 & 190 & 8/25 & 1 & 256/399 & 325.12 & 1.270/0.815 & 6.68/4.29 & 161.481 & 2.013\\\hline
\multicolumn{13}{l}{\textit{VGG-16 convolution results (timing boundaries vary by study)}}\\
OaA-FNT~\cite{xu2017fnt} & ASICON~2017 & VGG-16 (module) & XC7VX485T & 150 & 16/17 & --- & 256/--- & $264.60^{\dagger}$ & 1.034/--- & 6.89/--- & 188.928 & 1.401\\
OpenCL-Wino~\cite{bai2019opencl} & ICCC~2019 & VGG-16 (host wt.) & Arria 10 GX & 178 & 16 & --- & ---/544 & 214.10 & ---/0.394 & ---/2.21 & --- & ---\\
Fast-FFT~\cite{liang2020fast} & TCAD~2020 & VGG-16 (offline FFT) & ZC706 & 166 & 16 & 8 & ---/900 & 296.80 & ---/0.330 & ---/1.99 & --- & ---\\
Online-NTT~\cite{prasetiyo2023ntt} & TCAS-I~2023 & VGG-16 (11-ch HBM) & Alveo U50 & 200 & 8/21 & --- & 4096/4100 & 2859.50 & 0.698/0.697 & 3.49/3.49 & 601.7 & $\sim4.75$\\
CirConv-FFT~\cite{meng2026circonv} & TCAD~2026 & VGG-16 (offline FFT) & VCU118 & 250 & 8/16--56 & --- & 3072/4245 & $6213.00^{\dagger\ddagger}$ & 2.022/1.464 & 8.09/5.85 & 568.033 & 10.938\\
NeoNTT & This work & VGG-16 (online INT8) & XC7Z100 & 190 & 8/25 & 1 & 256/399 & \Vconv & 1.101/0.706 & 5.79/3.72 & 161.481 & 1.745\\\hline
\multicolumn{13}{l}{\textit{Model-level results under each study's execution conditions}}\\
HybridDNN~\cite{ye2020hybriddnn} & DAC~2020 & VGG-16 (Wino.+sp.) & XC7Z020 & 100 & 8/12 & --- & ---/220 & $83.30^{\ddagger}$ & ---/0.379 & ---/3.79 & 37.034 & 2.249\\
HybridDNN~\cite{ye2020hybriddnn} & DAC~2020 & VGG-16 (Wino.+sp.) & VU9P & 167 & 8/12 & --- & ---/5163 & $3375.70^{\ddagger}$ & ---/0.654 & ---/3.92 & 706.353 & 4.779\\
Full-Stack~\cite{liu2022fullstack} & TNNLS~2022 & VGG-16 (ARM) & Arria 10 GX1150 & 200 & 8 & 1 & ---/1473 & $1295.00^{\ddagger}$ & ---/0.879 & ---/4.40 & --- & ---\\
Arb.-Kernel~\cite{wang2024arbitrary} & ISCAS~2024 & RepLKNet-31 (spatial) & Arria 10 SoC & 200 & 8 & --- & ---/522 & $169.68^{\dagger}$ & ---/0.325 & ---/1.63 & --- & ---\\
Reconfig.-CE~\cite{meng2025sparse} & TCAS-I~2025 & VGG-16 (dense CE) & VC709 & 300 & 8 & --- & 2304/2432 & $1369.50^{\dagger}$ & 0.594/0.563 & 1.98/1.88 & 310.439 & 4.411\\
NRUCA~\cite{ye2026nruca} & TECS~2026 & VGG-16 (13C+3FC) & Alveo U250 & 300 & 8 & Multi & 2048/2381 & 619.30 & 0.302/0.260 & 1.01/0.87 & 300 & $\sim2.06$\\\hline
\multicolumn{13}{l}{\textit{Continuous batch-one inference entirely in PL}}\\
NeoNTT & This work & OpenPose (66 NTT) & XC7Z100 & 190 & 8/25 & 1 & 256/399 & \Onet & 1.010/0.648 & 5.32/3.41 & 161.481 & 1.601\\
NeoNTT & This work & VGG-16 (13C+5P+3FC) & XC7Z100 & 190 & 8/25 & 1 & 256/399 & \Vnet & 0.830/0.533 & 4.37/2.80 & 161.481 & 1.317\\
NeoNTT & This work & VGG-11 (8C+5P+3FC) & XC7Z100 & 190 & 8/25 & 1 & 256/399 & \Enet & 0.686/0.440 & 3.61/2.31 & 161.481 & 1.087\\
NeoNTT & This work & ResNet-34 (full) & XC7Z100 & 190 & 8/25 & 1 & 256/399 & \Rnet & 0.651/0.418 & 3.43/2.20 & 161.481 & 1.032\\\hline
\end{tabular*}
\par\smallskip\raggedright
Paired DSP counts and efficiencies list the core first and the full design second. Fast-FFT ratios use device capacity (900 DSPs). Dashes indicate unavailable data.\par
Paired bit widths denote operand/modulus (FNT and NTT), spatial/Winograd (HybridDNN), or input/FFT--IFFT (CirConv-FFT). NeoNTT efficiencies use unrounded data.\par
$^{\dagger}$Board timing and cycle estimates are not distinguished. \enspace $^{\ddagger}$Timing coverage of some operators or transfers is unclear. OpenCL-Wino does not specify the averaging method.
\end{table*}
\subsection{Deployment Accuracy and Hardware Fidelity}
We used 1,000 ImageNet-1K files for calibration and 49,000 for offline evaluation. With calibrated INT8 classifier heads, top-1 accuracy fell by 0.13 to 1.00 percentage points (pp) relative to 32-bit floating point (FP32) (Table~\ref{tab:accuracy}).

FPGA readbacks from 19 candidate programs matched the spatial INT8 reference byte for byte. For the accuracy tests, we updated only the classifier output scaling factors. All four calibrated classifiers matched their INT8 references in separate FPGA tests. Array issue counts and DDR3 read and write volumes matched those of the timed programs.

Offline replay showed no range violations on the tested ImageNet-1K and COCO val2017 inputs. A crafted input caused an integer dot product in VGG-16 conv5\_3 to wrap around, and the FPGA's output range check triggered spatial recomputation. When we changed NTT padding values in tests at 190~MHz, the hardware detected the resulting range violations and automatically recomputed the affected layers in the spatial domain. In all 114 fault-injection runs across six networks, the final outputs matched the spatial INT8 reference byte for byte. VGG-16 latency rose from 145.503~ms without fallback to 151.834~ms for a single conv5\_3 fallback and 252.387~ms when all seven protected layers fell back. Assuming approximately additive costs and equal fallback probability per protected layer, we interpolated between the measured no-fallback and all-fallback latencies. At probabilities of 0.1\%, 1\%, and 5\%, OpenPose had the largest estimated throughput losses of 0.15\%, 1.47\%, and 6.94\%, respectively.

\subsection{DSP and LUT Efficiency Across FPGA Accelerators}
NeoNTT's peak throughput on a single VGG-16 layer exceeds its whole-network throughput by 52.9\% [Fig.~\ref{fig:rates}(a)]. Table~\ref{tab:sota} therefore groups results by execution scope and lists core and total DSP counts where available.

On VGG-16 convolutions, NeoNTT sustains 5.79 direct-equivalent operations per array DSP per cycle, 44.8\% above the packed INT8 peak. Its throughput per array DSP per cycle is $1.66\times$ that of Online-NTT~\cite{prasetiyo2023ntt}, but its throughput per LUT is lower. Counting all 399 DSPs gives 3.72~GOPS/DSP/GHz. This exceeds the ratios in Table~\ref{tab:sota} for OpenCL-Wino~\cite{bai2019opencl}, Fast-FFT~\cite{liang2020fast}, and Online-NTT but falls below that of CirConv-FFT~\cite{meng2026circonv}.

NeoNTT occupies 87.75\% of the XC7Z100 slices and uses 58.21\% of its LUTs and 19.75\% of its DSPs [Fig.~\ref{fig:res}(a)]. After routing, the PE array uses 26,161 LUTs and 256 DSPs. The filter generator uses no DSPs but consumes 23,231 LUTs, or 14.4\% of the design total [Fig.~\ref{fig:res}(b)].

\subsection{Energy per Inference}
\begin{table}[!t]\centering
\caption{Estimated on-chip energy per VGG-16 inference by routing policy}\label{tab:energy}
\footnotesize\setlength{\tabcolsep}{2pt}
\begin{tabular*}{\linewidth}{@{\extracolsep{\fill}}lrrrrr@{}}
\hline\noalign{\smallskip}
Policy & \shortstack{Latency\\(ms)} & \shortstack{Power\\(W)} & \shortstack{Energy\\(J)} & GOPS/W & \shortstack{Saving\\(\%)}\\\hline
All-Spatial & 245.505 & 9.014 & 2.213 & 13.98 & ---\\
All-Eligible-NTT & 146.419 & 8.677 & \textbf{1.270} & \textbf{24.35} & \textbf{42.59}\\
Hybrid & \textbf{145.529} & 8.994 & 1.309 & 23.64 & 40.85\\
\hline
\end{tabular*}
\par\smallskip\raggedright
Energy equals measured latency times estimated on-chip power, including static power and the processing system. Off-chip DDR3 power is excluded.
\end{table}
Both NTT policies reduced estimated on-chip energy by about 40\% relative to all-spatial execution (Table~\ref{tab:energy}). Hybrid execution was fastest.

\section{Discussion and Future Directions}
Even after butterfly pruning, intermediate bit-width optimization, and hardware reuse, the online filter generator uses 88.8\% as many LUTs as the PE array. This cost stems mainly from the wide datapaths required by our single-modulus NTT. With the chosen modulus, transforming 8-bit weights produces 25-bit spectral coefficients. We use shifts to multiply by twiddle factors. Performing many wide additions, subtractions, and modular reductions in parallel consumes substantial logic. By contrast, the PE array relies on DSP slices for most of its arithmetic.

Given the limited logic resources on the XC7Z100, we use one filter generator and one 64-PE array. However, all spatial tiles of a convolutional layer share the same weights. On a larger FPGA, the generator could therefore broadcast each filter spectrum to multiple PE groups in an expanded array. These groups could process different tiles in parallel, increasing compute capacity without replicating the generator and amortizing its hardware cost across tiles.

\section{Conclusion}
NeoNTT shares all 256 array DSPs between packed INT8 spatial convolution and exact modulo-$(2^{24}+1)$ NTT-domain accumulation. The zero-DSP filter generator keeps pace with activation replay without storing filter spectra off chip. On VGG-16 convolutions, the shared array delivers 5.79 direct-equivalent operations per DSP per cycle.

{\widowpenalty=10000
One 190~MHz XC7Z100 bitstream supports 17 configurations of 15 CNN models. Across eight whole-network policy comparisons, hybrid execution achieves a geometric mean speedup of $1.29\times$ over all-spatial execution. All verified FPGA readbacks match the spatial INT8 reference byte for byte. Translating arithmetic savings into network speedup requires sustaining the array's operand supply and accounting for downstream processing and data movement in domain selection.\par}

\IEEEtriggeratref{30}
\bibliographystyle{IEEEtran}
\bibliography{references}

\begin{thebibliography}{10}
\providecommand{\url}[1]{#1}
\csname url@samestyle\endcsname
\providecommand{\newblock}{\relax}
\providecommand{\bibinfo}[2]{#2}
\providecommand{\BIBentrySTDinterwordspacing}{\spaceskip=0pt\relax}
\providecommand{\BIBentryALTinterwordstretchfactor}{4}
\providecommand{\BIBentryALTinterwordspacing}{\spaceskip=\fontdimen2\font plus
\BIBentryALTinterwordstretchfactor\fontdimen3\font minus
  \fontdimen4\font\relax}
\providecommand{\BIBforeignlanguage}[2]{{%
\expandafter\ifx\csname l@#1\endcsname\relax
\typeout{** WARNING: IEEEtran.bst: No hyphenation pattern has been}%
\typeout{** loaded for the language `#1'. Using the pattern for}%
\typeout{** the default language instead.}%
\else
\language=\csname l@#1\endcsname
\fi
#2}}
\providecommand{\BIBdecl}{\relax}
\BIBdecl

\bibitem{howard2019mobilenetv3}
A.~Howard, M.~Sandler, G.~Chu, L.-C. Chen, B.~Chen, M.~Tan, W.~Wang, Y.~Zhu,
  R.~Pang, V.~Vasudevan, Q.~V. Le, and H.~Adam, ``Searching for
  {MobileNetV3},'' in \emph{Proc. IEEE/CVF ICCV}, 2019, pp. 1314--1324.

\bibitem{cao2017paf}
Z.~Cao, T.~Simon, S.-E. Wei, and Y.~Sheikh, ``Realtime multi-person {2D} pose
  estimation using part affinity fields,'' in \emph{Proc. IEEE CVPR}, 2017, pp.
  1302--1310.

\bibitem{liu2022convnext}
Z.~Liu, H.~Mao, C.-Y. Wu, C.~Feichtenhofer, T.~Darrell, and S.~Xie, ``A
  {ConvNet} for the 2020s,'' in \emph{Proc. IEEE/CVF CVPR}, 2022, pp.
  11\,966--11\,976.

\bibitem{ding2022replknet}
X.~Ding, X.~Zhang, J.~Han, and G.~Ding, ``Scaling up your kernels to
  {$31\times31$}: Revisiting large kernel design in {CNNs},'' in \emph{Proc.
  IEEE/CVF CVPR}, 2022, pp. 11\,953--11\,965.

\bibitem{szegedy2015going}
C.~Szegedy, W.~Liu, Y.~Jia, P.~Sermanet, S.~Reed, D.~Anguelov, D.~Erhan,
  V.~Vanhoucke, and A.~Rabinovich, ``Going deeper with convolutions,'' in
  \emph{Proc. IEEE CVPR}, 2015, pp. 1--9.

\bibitem{guo2018angel}
K.~Guo, L.~Sui, J.~Qiu, J.~Yu, J.~Wang, S.~Yao, S.~Han, Y.~Wang, and H.~Yang,
  ``{Angel-Eye}: A complete design flow for mapping {CNN} onto embedded
  {FPGA},'' \emph{IEEE Trans. Comput.-Aided Design Integr. Circuits Syst.},
  vol.~37, no.~1, pp. 35--47, 2018.

\bibitem{wu2024amoeba}
X.~Wu, M.~Wang, J.~Lin, and Z.~Wang, ``{Amoeba}: An efficient and flexible
  {FPGA}-based accelerator for arbitrary-kernel {CNNs},'' \emph{IEEE Trans.
  VLSI Syst.}, vol.~32, no.~6, pp. 1086--1099, 2024.

\bibitem{wang2024arbitrary}
M.~Wang, X.~Wu, J.~Lin, and Z.~Wang, ``An {FPGA}-based accelerator enabling
  efficient support for {CNNs} with arbitrary kernel sizes,'' in \emph{Proc.
  IEEE Int. Symp. Circuits Syst. (ISCAS)}, 2024, pp. 1--5.

\bibitem{choi2022edge}
K.~Choi and G.~E. Sobelman, ``An efficient {CNN} accelerator for low-cost edge
  systems,'' \emph{ACM Trans. Embed. Comput. Syst.}, vol.~21, no.~4, pp.
  44:1--44:20, 2022.

\bibitem{waeijen2021convfusion}
L.~Waeijen, S.~Sioutas, M.~Peemen, M.~Lindwer, and H.~Corporaal,
  ``{ConvFusion}: A model for layer fusion in convolutional neural networks,''
  \emph{IEEE Access}, vol.~9, pp. 168\,245--168\,267, 2021.

\bibitem{yun2021mobilenets}
S.~Yun and A.~Wong, ``Do all {MobileNets} quantize poorly? {G}aining insights
  into the effect of quantization on depthwise separable convolutional networks
  through the eyes of multi-scale distributional dynamics,'' in \emph{Proc.
  IEEE/CVF CVPRW}, 2021, pp. 2447--2456.

\bibitem{lavin2016fast}
A.~Lavin and S.~Gray, ``Fast algorithms for convolutional neural networks,'' in
  \emph{Proc. IEEE CVPR}, 2016, pp. 4013--4021.

\bibitem{meng2025mixed}
Y.~Meng, J.~Wu, S.~Xiang, J.~Wang, J.~Hou, Z.~Lin, and C.~Yang, ``A
  high-throughput and flexible {CNN} accelerator based on mixed-radix {FFT}
  method,'' \emph{IEEE Trans. Circuits Syst. I, Reg. Papers}, vol.~72, no.~2,
  pp. 816--829, 2025.

\bibitem{meng2026circonv}
Y.~Meng, J.~Wang, Q.~Fu, S.~Xiang, J.~Hou, Z.~Lin, G.~Li, and C.~Yang,
  ``Low-overhead {CNN} acceleration via {FFT}-based circular convolution and
  partially pipelined dataflow,'' \emph{IEEE Trans. Comput.-Aided Design
  Integr. Circuits Syst.}, vol.~45, no.~7, pp. 3276--3290, 2026.

\bibitem{liu2024spectral}
S.~Liu, D.~Fan, and W.~Luk, ``Design of fully spectral {CNNs} for efficient
  {FPGA}-based acceleration,'' \emph{IEEE Trans. Neural Netw. Learn. Syst.},
  vol.~35, no.~6, pp. 8111--8123, 2024.

\bibitem{liu2023kernelsharing}
B.~Liu, H.~Liang, J.~Wu, X.~Chen, P.~Liu, and Y.~Han, ``Accelerating
  convolutional neural networks in frequency domain via kernel-sharing
  approach,'' in \emph{Proc. 28th Asia South Pac. Des. Autom. Conf. (ASP-DAC)},
  2023, pp. 733--738.

\bibitem{niu2020reuse}
Y.~Niu, R.~Kannan, A.~Srivastava, and V.~K. Prasanna, ``Reuse kernels or
  activations? {A} flexible dataflow for low-latency spectral {CNN}
  acceleration,'' in \emph{Proc. ACM/SIGDA Int. Symp. Field-Program. Gate
  Arrays (FPGA)}, 2020, pp. 266--276.

\bibitem{barabasz2020error}
B.~Barabasz, A.~Anderson, K.~M. Soodhalter, and D.~Gregg, ``Error analysis and
  improving the accuracy of {Winograd} convolution for deep neural networks,''
  \emph{ACM Trans. Math. Softw.}, vol.~46, no.~4, pp. 37:1--37:33, 2020.

\bibitem{agarwal1975ntt}
R.~C. Agarwal and C.~S. Burrus, ``Number theoretic transforms to implement fast
  digital convolution,'' \emph{Proc. IEEE}, vol.~63, no.~4, pp. 550--560, 1975.

\bibitem{agarwal1974fnt}
------, ``Fast convolution using {Fermat} number transforms with applications
  to digital filtering,'' \emph{IEEE Trans. Acoust., Speech, Signal Process.},
  vol.~22, no.~2, pp. 87--97, 1974.

\bibitem{xu2017fnt}
W.~Xu, X.~You, and C.~Zhang, ``Using {Fermat} number transform to accelerate
  convolutional neural network,'' in \emph{Proc. IEEE 12th Int. Conf. ASIC
  (ASICON)}, 2017, pp. 1033--1036.

\bibitem{zhu2019diminished}
B.~Zhu, N.~Ahmed, J.~Peltenburg, K.~Bertels, and Z.~Al-Ars, ``Diminished-1
  {Fermat} number transform for integer convolutional neural networks,'' in
  \emph{Proc. IEEE 4th Int. Conf. Big Data Anal. (ICBDA)}, 2019, pp. 47--52.

\bibitem{he2024sfc}
L.~He, Y.~Zhao, R.~Gao, Y.~Du, and L.~Du, ``{SFC}: Achieve accurate fast
  convolution under low-precision arithmetic,'' in \emph{Proc. 41st Int. Conf.
  Mach. Learn. (ICML)}, vol. 235, 2024, pp. 18\,081--18\,093.

\bibitem{prasetiyo2023ntt}
Prasetiyo, S.~Hong, Y.~F. Arthanto, and J.-Y. Kim, ``Accelerating deep
  convolutional neural networks using number theoretic transform,'' \emph{IEEE
  Trans. Circuits Syst. I, Reg. Papers}, vol.~70, no.~1, pp. 315--326, 2023.

\bibitem{li2024neocnn}
X.~Li, Y.~Liu, F.~Jiang, C.~Li, Y.~Fu, W.~Zhang, and J.~Xu, ``{NeOCNN}:
  {NTT}-enabled optical convolution neural network accelerator,'' in
  \emph{Proc. 38th ACM Int. Conf. Supercomput. (ICS)}, 2024, pp. 352--362.

\bibitem{kala2019uniwig}
S.~Kala, B.~R. Jose, J.~Mathew, and S.~Nalesh, ``High-performance {CNN}
  accelerator on {FPGA} using unified {Winograd-GEMM} architecture,''
  \emph{IEEE Trans. VLSI Syst.}, vol.~27, no.~12, pp. 2816--2828, 2019.

\bibitem{ye2020hybriddnn}
H.~Ye, X.~Zhang, Z.~Huang, G.~Chen, and D.~Chen, ``{HybridDNN}: A framework for
  high-performance hybrid {DNN} accelerator design and implementation,'' in
  \emph{Proc. 57th ACM/IEEE Des. Autom. Conf. (DAC)}, 2020, pp. 1--6.

\bibitem{alam2022point}
S.~A. Alam, A.~Anderson, B.~Barabasz, and D.~Gregg, ``{Winograd} convolution
  for deep neural networks: Efficient point selection,'' \emph{ACM Trans.
  Embed. Comput. Syst.}, vol.~21, no.~6, pp. 80:1--80:28, 2022.

\bibitem{huang2020dwm}
D.~Huang, X.~Zhang, R.~Zhang, T.~Zhi, D.~He, J.~Guo, C.~Liu, Q.~Guo, Z.~Du,
  S.~Liu, T.~Chen, and Y.~Chen, ``{DWM}: A decomposable {Winograd} method for
  convolution acceleration,'' \emph{Proc. AAAI Conf. Artif. Intell.}, vol.~34,
  no.~4, pp. 4174--4181, 2020.

\bibitem{wang2024lowprecision}
X.~Wang, G.~Li, Z.~Jia, X.~Feng, and Y.~Wang, ``Fast convolution meets low
  precision: Exploring efficient quantized {Winograd} convolution on modern
  {CPUs},'' \emph{ACM Trans. Archit. Code Optim.}, vol.~21, no.~1, pp.
  5:1--5:26, 2024.

\bibitem{andri2022tapwise}
R.~Andri, B.~Bussolino, A.~Cipolletta, L.~Cavigelli, and Z.~Wang, ``Going
  further with {Winograd} convolutions: Tap-wise quantization for efficient
  inference on {$4\times4$} tiles,'' in \emph{Proc. 55th IEEE/ACM Int. Symp.
  Microarchit. (MICRO)}, 2022, pp. 582--598.

\bibitem{mori2023winotrain}
P.~Mori, S.~B. Sampath, L.~Frickenstein, M.~R. Vemparala, N.~Fasfous,
  A.~Frickenstein, W.~Stechele, and C.~Passerone, ``{WinoTrain}:
  {Winograd}-aware training for accurate full 8-bit convolution acceleration,''
  in \emph{Proc. 60th ACM/IEEE Des. Autom. Conf. (DAC)}, 2023, pp. 1--6.

\bibitem{mori2024winovici}
P.~Mori, L.~Frickenstein, S.~B. Sampath, M.~Thoma, N.~Fasfous, M.~R. Vemparala,
  A.~Frickenstein, C.~Unger, W.~Stechele, D.~Mueller-Gritschneder, and
  C.~Passerone, ``{Wino Vidi Vici}: Conquering numerical instability of 8-bit
  {Winograd} convolution for accurate inference acceleration on edge,'' in
  \emph{Proc. IEEE/CVF WACV}, 2024, pp. 53--62.

\bibitem{chen2023paw}
T.~Chen, W.~Xu, W.~Chen, P.~Wang, and J.~Cheng, ``Towards efficient and
  accurate {Winograd} convolution via full quantization,'' in \emph{Adv. Neural
  Inf. Process. Syst.}, vol.~36, 2023, pp. 20\,164--20\,178.

\bibitem{fernandez2020winograd}
J.~Fernandez-Marques, P.~N. Whatmough, A.~Mundy, and M.~Mattina, ``Searching
  for {Winograd}-aware quantized networks,'' in \emph{Proc. Mach. Learn.
  Syst.}, vol.~2, 2020, pp. 14--29.

\bibitem{protsenko2024quantfriendly}
V.~Protsenko, V.~Kryzhanovskiy, and A.~Filippov, ``Quantization-friendly
  {Winograd} transformations for convolutional neural networks,'' in
  \emph{Proc. ECCV 2024}, vol. 15116, 2024, pp. 178--194.

\bibitem{simonyan2015very}
K.~Simonyan and A.~Zisserman, ``Very deep convolutional networks for
  large-scale image recognition,'' in \emph{Proc. Int. Conf. Learn. Represent.
  (ICLR)}, 2015.

\bibitem{iandola2016squeeze}
F.~N. Iandola, S.~Han, M.~W. Moskewicz, K.~Ashraf, W.~J. Dally, and K.~Keutzer,
  ``{SqueezeNet}: {AlexNet}-level accuracy with {$50\times$} fewer parameters
  and {$<0.5$\,MB} model size,'' \emph{arXiv preprint arXiv:1602.07360}, 2016.

\bibitem{ignatov2020pynet}
A.~Ignatov, L.~{Van Gool}, and R.~Timofte, ``Replacing mobile camera {ISP} with
  a single deep learning model,'' in \emph{Proc. IEEE/CVF CVPRW}, 2020, pp.
  2275--2285.

\bibitem{he2016deep}
K.~He, X.~Zhang, S.~Ren, and J.~Sun, ``Deep residual learning for image
  recognition,'' in \emph{Proc. IEEE CVPR}, 2016, pp. 770--778.

\bibitem{williams2009roofline}
S.~Williams, A.~Waterman, and D.~Patterson, ``{Roofline}: An insightful visual
  performance model for multicore architectures,'' \emph{Commun. ACM}, vol.~52,
  no.~4, pp. 65--76, 2009.

\bibitem{krizhevsky2012imagenet}
A.~Krizhevsky, I.~Sutskever, and G.~E. Hinton, ``{ImageNet} classification with
  deep convolutional neural networks,'' in \emph{Adv. Neural Inf. Process.
  Syst.}, vol.~25, 2012, pp. 1097--1105.

\bibitem{sandler2018mobilenetv2}
M.~Sandler, A.~Howard, M.~Zhu, A.~Zhmoginov, and L.-C. Chen, ``{MobileNetV2}:
  Inverted residuals and linear bottlenecks,'' in \emph{Proc. IEEE/CVF CVPR},
  2018, pp. 4510--4520.

\bibitem{bai2019opencl}
Z.~Bai, H.~Fan, L.~Liu, L.~Liu, and D.~Wang, ``An {OpenCL}-based {FPGA}
  accelerator with the {Winograd}'s minimal filtering algorithm for convolution
  neuron networks,'' in \emph{Proc. IEEE 5th Int. Conf. Comput. Commun.
  (ICCC)}, 2019, pp. 277--282.

\bibitem{liang2020fast}
Y.~Liang, L.~Lu, Q.~Xiao, and S.~Yan, ``Evaluating fast algorithms for
  convolutional neural networks on {FPGAs},'' \emph{IEEE Trans. Comput.-Aided
  Design Integr. Circuits Syst.}, vol.~39, no.~4, pp. 857--870, 2020.

\bibitem{liu2022fullstack}
S.~Liu, H.~Fan, M.~Ferianc, X.~Niu, H.~Shi, and W.~Luk, ``Toward full-stack
  acceleration of deep convolutional neural networks on {FPGAs},'' \emph{IEEE
  Trans. Neural Netw. Learn. Syst.}, vol.~33, no.~8, pp. 3974--3987, 2022.

\bibitem{meng2025sparse}
Y.~Meng, J.~Wang, S.~Xiang, J.~Hou, Z.~Lin, K.~Mei, and C.~Yang, ``Rethinking
  the designing of convolution engine for reconfigurable {CNN} accelerator
  using sparse-based design scheme,'' \emph{IEEE Trans. Circuits Syst. I, Reg.
  Papers}, vol.~72, no.~8, pp. 3983--3996, 2025.

\bibitem{ye2026nruca}
W.~Ye, H.~Li, X.~Zhou, H.~Pi, and K.~Li, ``A design of network reconfigurable
  universal {CNN} accelerator based on {FPGA},'' \emph{ACM Trans. Embed.
  Comput. Syst.}, vol.~25, no.~5, pp. 80:1--80:24, 2026.

\end{thebibliography}
\end{document}